\documentclass[a4paper,fleqn]{cas-dc}

\usepackage[table]{xcolor} 
\usepackage[numbers]{natbib}
\usepackage{amsmath,graphicx}
\usepackage{float}
\usepackage{bbding}
\usepackage{color}
\usepackage[table]{xcolor}
\usepackage{enumitem}
\usepackage{multirow}
\usepackage{etoolbox,siunitx}
\usepackage{booktabs}
\usepackage{balance}
\usepackage{amssymb}
\usepackage{bm}
\usepackage{arydshln}
\usepackage{circledsteps}
\usepackage{caption}
\usepackage{hyperref}
\usepackage{siunitx}
\usepackage{pifont}
\newcommand{\cmark}{\ding{51}} % ✓
\newcommand{\xmark}{\ding{55}} % ✗
\definecolor{bestblue}{RGB}{210,235,250}
\definecolor{secondorange}{RGB}{255,229,204}

\usepackage{float}

\def\tsc#1{\csdef{#1}{\textsc{\lowercase{#1}}\xspace}}
\tsc{WGM}
\tsc{QE}
\tsc{EP}
\tsc{PMS}
\tsc{BEC}
\tsc{DE}
\begin{document}
\let\WriteBookmarks\relax
\def\floatpagepagefraction{1}
\def\textpagefraction{.001}
% \shorttitle{Leveraging social media news}
% \shorttitle{Speak Naturally, Enroll Seamlessly}
\shorttitle{MC-TSE with Seamless Speaker Enrollment}
% \shortauthors{J.K. Krishnan et~al.}
\shortauthors{T. Ling et~al.}

% \title [mode = title]{This is a specimen $a_b$ title}  
%\title [mode = title]{Speak Naturally, Enroll Seamlessly}
\title [mode = title]{
Low-Complexity Multi-Channel Target Speaker Extraction on Hearables with Seamless Speaker Enrollment
}

% Meet someone naturally, remember their voice seamlessly, and hear them clearly wherever they move.

% \tnotemark[1,2]

% \tnotetext[1]{This document is the results of the research
%    project funded by the National Science Foundation.}

% \tnotetext[2]{The second title footnote which is a longer text matter
%    to fill through the whole text width and overflow into
%    another line in the footnotes area of the first page.}

% \author[1,3]{J.K. Krishnan}[type=editor,
%                         auid=000,bioid=1,
%                         prefix=Sir,
%                         role=Researcher,
%                         orcid=0000-0001-0000-0000]

% \cormark[1]
% \ead{jkk@example.in}
% \ead[url]{www.jkkrishnan.in}

%\address[1]{, Street 129, 1043 NX Amsterdam, The Netherlands}
% \affiliation[1]{organization={Department of Physics, J.K. Institute of Science},
%                 addressline={Jawahar Nagar}, 
%                 city={Trivandrum},
% %               citysep={}, % Uncomment if no comma needed between city and postcode
%                 postcode={695013}, 
%                 state={Kerala},
%                 country={India}}

\author[1]{Tongtao Ling}[style=chinese]
\credit{Writing – original draft, Methodology, Investigation,
Data curation, Conceptualization}

\author[1,2]{Pengjie Shen}[style=chinese]
\credit{Methodology, Conceptualization}
\author[1]{Shulin He}[style=chinese]
\credit{Formal analysis, Validation}
\author[1]{Yuxuan Ma}[style=chinese]
\credit{Data curation, Validation}
\author[3]{Yue Qiao}[style=chinese]
\credit{Methodology, Conceptualization, Data curation, Funding acquisition}
\author[3]{Fan Fan}[style=chinese]
\credit{Conceptualization, Funding acquisition}
\author[1]{Zhong-Qiu Wang}[style=chinese, type=editor, orcid=0000-0002-4204-9430]
\ead{wang.zhongqiu41@gmail.com}
\cormark[1]

\affiliation[1]{organization={Department of Computer Science and Engineering, Southern University of Science and Technology},
                % addressline={Jawahar Nagar}, 
                city={Shenzhen},
%               citysep={}, % Uncomment if no comma needed between city and postcode
                % postcode={695013}, 
                % state={Kerala},
                country={China}}

% \author[2,3]{William {J. Hansen}}[%
%    role=Co-ordinator,
%    suffix=Jr,
% \ead{wjh@example.org}
% \ead[URL]{https://www.university.org}

\credit{Writing – review \& editing, Supervision, Methodology, Formal analysis}

% \affiliation[2]{organization={World Scientific University},
%                 addressline={Street 29}, 
%                 postcode={1011 NX}, 
%                 postcodesep={}, 
%                 city={Amsterdam},
%                 country={The Netherlands}}

\affiliation[2]{organization={College of Computer Science, Inner Mongolia University},
                % addressline={Street 29}, 
                % postcode={1011 NX}, 
                % postcodesep={}, 
                city={Hohhot},
                country={China}
                }
                
% \author[1,3]{T. Rafeeq}
% \cormark[2]
% \fnmark[1,3]
% \ead{t.rafeeq@example.in}
% \ead[URL]{www.campus.in}

% \affiliation[3]{organization={University of Intelligent Studies},
%                 addressline={Street 15}, 
%                 city={Jabaldesh},
%                 postcode={825001}, 
%                 state={Orissa}, 
%                 country={India}}

\affiliation[3]{organization={Institute of Media Technology and Experience Design, Huawei},
                % addressline={Street 15}, 
                city={Shenzhen},
                % postcode={825001}, 
                % state={Orissa}, 
                country={China}
                }

\cortext[cor1]{Corresponding author}
% \cortext[cor2]{Principal corresponding author}
% \fntext[fn1]{This is the first author footnote, but is common to third
% \fntext[fn2]{Another author footnote, this is a very long footnote and
%   it should be a really long footnote. But this footnote is not yet
%   sufficiently long enough to make two lines of footnote text.}

% \nonumnote{This note has no numbers. In this work we demonstrate $a_b$
%   the formation Y\_1 of a new type of polariton on the interface
%   between a cuprous oxide slab and a polystyrene micro-sphere placed

% \begin{abstract}
% This template helps you to create a properly formatted \LaTeX\ manuscript.

% \noindent\texttt{\textbackslash begin{abstract}} \dots 
% \texttt{\textbackslash end{abstract}} and
% \verb+\begin{keyword}+ \verb+...+ \verb+\end{keyword}+ 
% which
% contain the abstract and keywords respectively. 

% \noindent Each keyword shall be separated by a \verb+\sep+ command.
% \end{abstract}

\begin{abstract}
In noisy-reverberant conditions with multiple concurrent speakers, multi-channel target speaker extraction (MC-TSE) can be designed to enable a selective hearing experience on hearable devices by extracting, in real time, the speech of a targeted speaker the wearer wants to hear.
On hearables, this is a challenging task as they are edge devices with limited computing capabilities. 
In addition, existing TSE systems are typically conditioned on a speaker embedding extracted from a pre-recorded enrollment utterance of the target speaker, requiring the target speaker to provide a reference utterance beforehand.
On hearables, such an enrollment procedure can be inconvenient for everyday use, as the wearer, in an environment with multiple speakers, may want to hear a speaker currently active, but not enrolled beforehand.
In this context, we propose a real-time, ultra-low-complexity MC-TSE system that enables online target speaker enrollment during natural conversation in noisy-reverberant, multi-speaker conditions, a paradigm we refer to as \textit{seamless speaker enrollment}.
Specifically, an enrollment network exploits spatial cues to enhance a target speaker located within a $\pm30^\circ$ range surrounding the frontal direction while suppressing interferences outside, and simultaneously computes a \textit{frequency-aware speaker embedding} from the enhanced target speech in a causal, streaming manner.
This embedding is then used to condition a causal, lightweight TSE network, allowing the enrolled speaker to be tracked and extracted even if the speaker has moved away from the frontal region.
The proposed paradigm avoids a separate offline speaker-encoding procedure and is tailored for resource-constrained hearable devices. 
The enrollment network has only $0.12$ M parameters and a computational cost of $1.05$ GMACs/s, while the streaming TSE network requires $0.11$ M parameters and $0.94$ GMACs/s. 
Evaluation results on real-recorded noisy-reverberant multi-speaker mixtures show strong performance.
Deployment on a hearable prototype further confirms the effectiveness.
\end{abstract}

% \includegraphics{figs/cas-grabs.pdf}

% \begin{highlights}
% \item Research highlights item 1
% \item Research highlights item 2
% \item Research highlights item 3
% \end{highlights}

% \begin{highlights}
% \item We propose a low-complexity multi-channel target speaker extraction (TSE) framework for hearable devices without requiring pre-recorded enrollment speech. It can seamlessly enroll target speaker on the fly from noisy-reverberant multi-speaker mixture recordings.

% \item The enrollment and TSE networks are both designed to be light-weighted and low-complexity. Their model parameters and computational costs are respectively $0.12$ M and $1.05$ GMACs/s, and $0.11$ M and $0.94$ GMACs/s.

% \item We propose frequency-aware speaker embeddings that outperform conventional global speaker embeddings (which lose frequency details), and propose a frequency-aware speaker gating mechanism to leverage the frequency-aware speaker embeddings for TSE.

% \item %The trained models are not only evaluated on simulated but also real-recorded mixtures.
% The trained models are deployed on a hearable prototype and show strong performance on real-recorded signals.
% \end{highlights}

% \begin{keywords}
% quadrupole exciton \sep polariton \sep \WGM \sep \BEC
% \end{keywords}


\maketitle

\section{Introduction}

%Imagine wearing a smart hearables in a crowded environment, where multiple people are speaking simultaneously. If you are engaged to hear anyone, the hearables can automatically remember the desired speaker's voice in real time, without prior enrollment.
%Realizing this vision requires low-complexity selective hearing technique on edge devices with real-time, seamless speaker enrollment.

Imagine a smart hearable device, with which the wearer can selectively hear any of the speakers in real time in noisy-reverberant environments with multiple concurrent speakers, even if the speaker is not enrolled beforehand.
Realizing this vision requires us to solve two problems: convenient speaker enrollment that can seamlessly enroll any targeted speaker on the fly and accurate target-speech extraction based on the speech characteristics of the enrolled speaker.
In addition, the computation should be performed solely on the hearable, which typically has limited computing capability.
To realize this vision, multi-channel target speaker extraction (MC-TSE) provides a promising technical foundation.
It can leverage target direction information in addition to speaker embeddings to identify the target speaker \cite{zmolikova2023neural,veluri2024look,alcala2025location,Chen2024SoundBubble}. 
Deploying it on hearables requires not only real-time processing under tight computational constraints but also seamless acquisition of target cues in everyday use.

\textit{Look Once to Hear} \cite{veluri2024look} takes a major step toward this vision by exploiting a natural spatial prior during speaker enrollment. 
It assumes that the wearer briefly looks toward the target speaker so that the target can be identified from a multi-channel recording. 
Its enrollment network first processes the enrollment signal using a non-causal TFGridNet \cite{Wang2023TFGridNet} to produce a three-dimensional channel-time-frequency representation. 
At each time frame, the channel-frequency representation is then projected to a lower-dimensional vector, followed by temporal averaging to obtain a single global speaker embedding. 
During training, the embedding is optimized through knowledge distillation \cite{hinton2015distilling} to approximate a reference d-vector extracted from the corresponding clean target speech using a pre-trained speaker embedding model \cite{veluri2024look}. 
This formulation eliminates the need for a pre-recorded enrollment utterance
and demonstrates that spatial information available during natural human-to-human interaction can be used to establish speaker identity.

\begin{figure}
    \centering
    \includegraphics[width=1.0\linewidth]{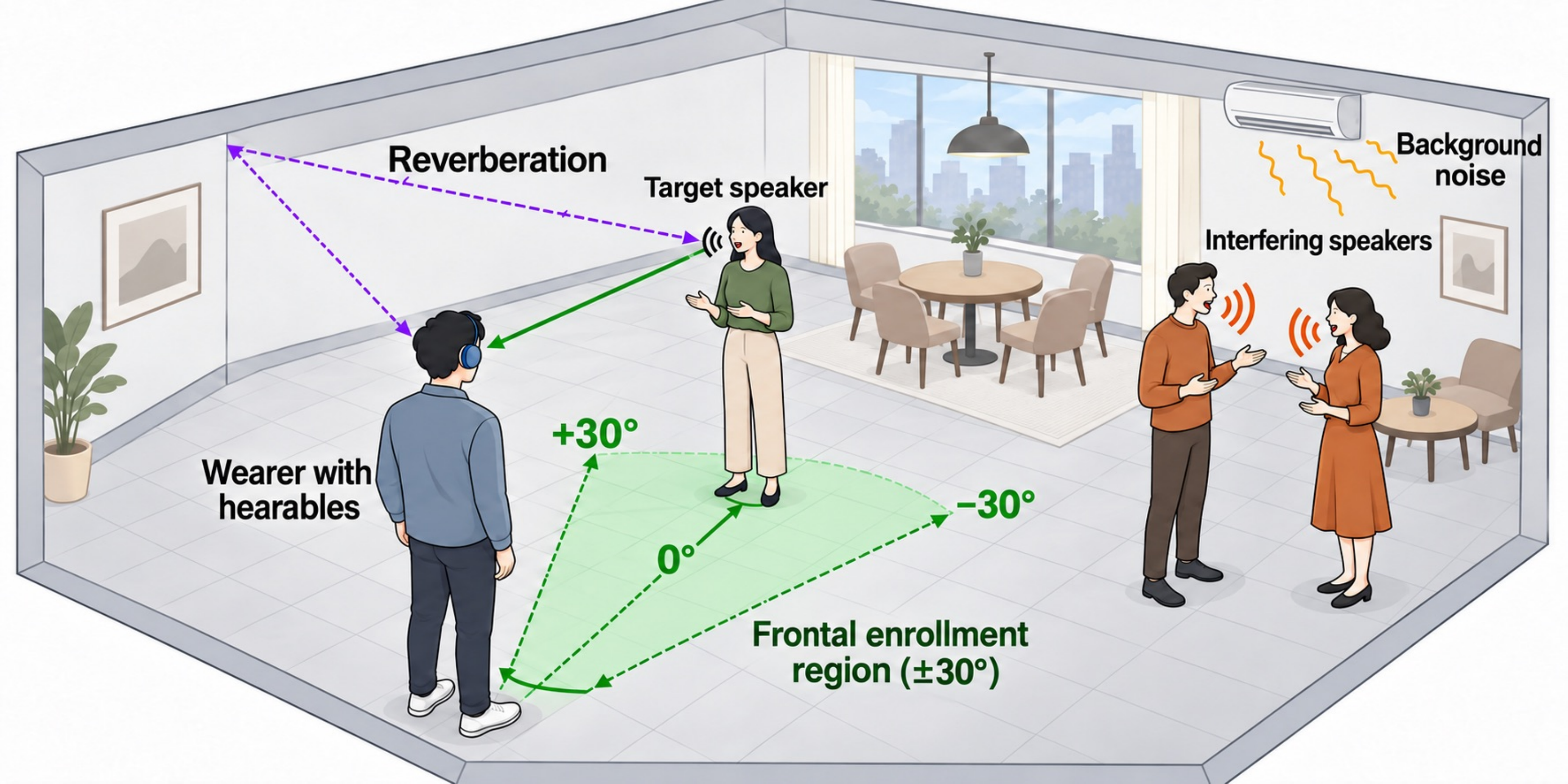}
    \caption{
    Illustration of seamless speaker enrollment.
    During a brief  
    %natural conversation
    enrollment period, the target speaker is assumed to lie inside a broad frontal region ($\pm30^\circ$) relative to the wearer, while interfering speakers are located outside. 
    The target speech is enhanced and speaker embedding continuously updated in an online, real-time manner. 
    Once enrollment is complete, the extracted embedding is used to condition subsequent TSE.
    }
    \label{fig:seamless_enrollment}
\end{figure}

However, several challenges remain when such an enrollment mechanism is deployed on resource-constrained hearable devices. 
First, the non-causal TFGridNet used during enrollment performs extensive time-frequency (T-F) modeling and requires access to the entire enrollment segment, resulting in large computational and memory costs. 
However, practical hearables has stringent constraints on both computation and run-time memory \cite{fedorov20_interspeech}, which makes a large non-causal enrollment network difficult to run on device. 
Second, compressing the entire enrollment utterance to a single global embedding discards frequency-dependent speaker characteristics that may provide useful information for subsequent speaker extraction. 
Third, an offline enrollment formulation introduces a separation between enrollment and extraction: the system must first collect sufficient enrollment speech, compute the speaker embedding, and only then use it to condition the TSE network. 
Ideally, for real-time interaction, it is preferable to compute the speaker embedding progressively as enrollment speech arrives.

To address the challenges, we propose a \textit{seamless speaker enrollment} (SSE) paradigm for low-complexity MC-TSE. 
The key idea is to transform a short period of natural human-to-human interaction into speaker enrollment without requiring a dedicated enrollment utterance. 
During enrollment, as shown in Fig. \ref{fig:seamless_enrollment}, the target speaker is assumed to lie inside a broad frontal region, while competing speakers may appear outside. 
By exploiting multi-channel spatial cues, a lightweight causal enrollment network enhances the frontal target speech and simultaneously computes its speaker embedding in an online, streaming manner. 
Once the target identity is established, the frontal constraint is no longer required, and the enrolled speaker can be extracted regardless of its spatial location.

\begin{figure}
    \centering
\includegraphics[width=1.0\linewidth]{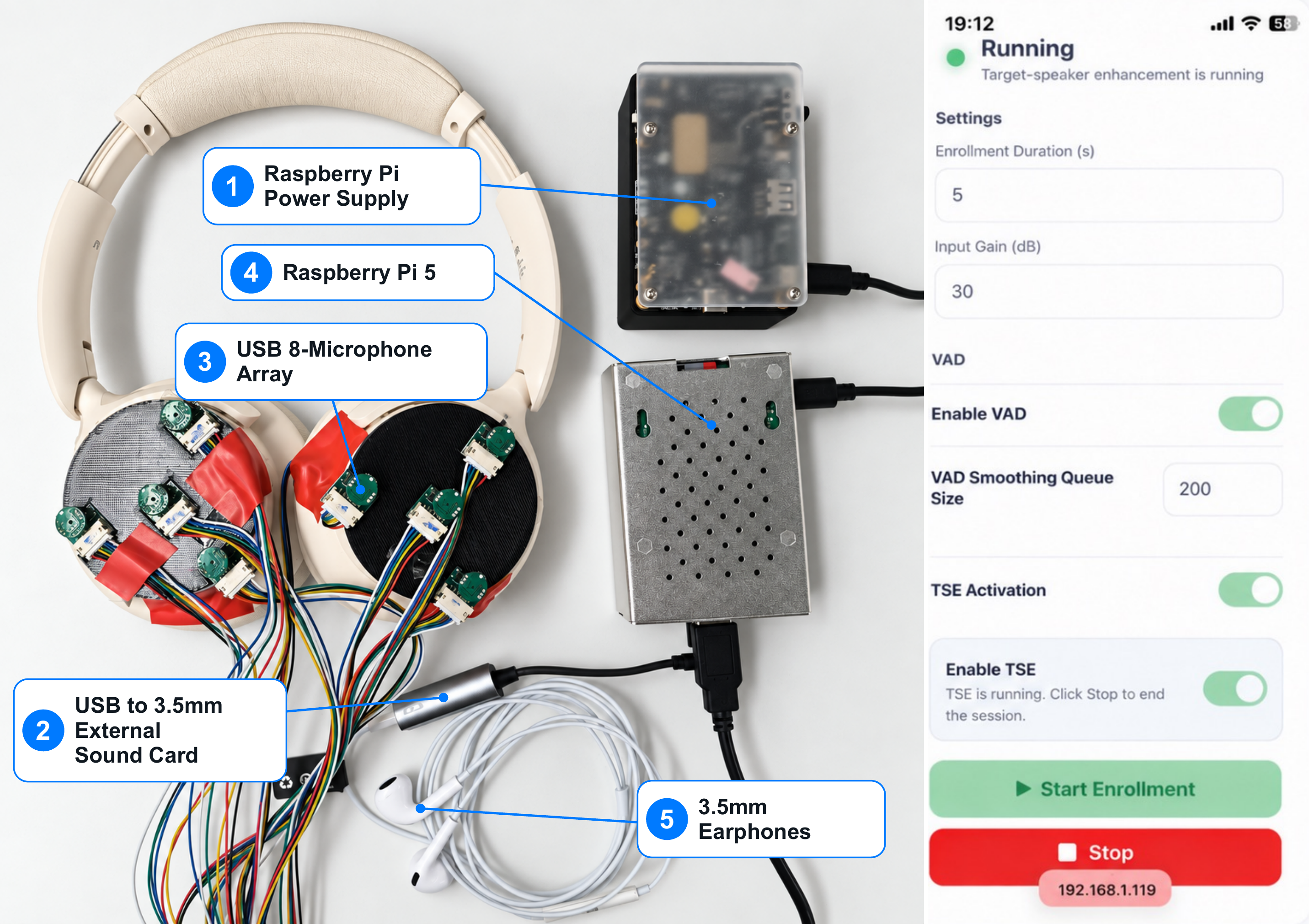}
    \caption{
    %Our hearable prototype.
    Hearable prototype and web-based control interface.
    }
    \label{fig:tse_device}
%\end{figure}

%\begin{figure}
\centering
\includegraphics[width=0.75\columnwidth]{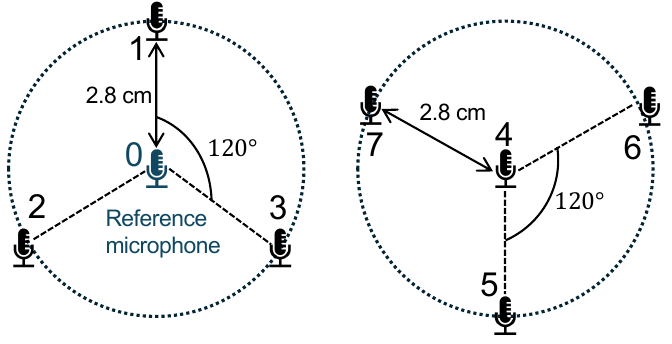}
\caption{Microphone-array geometry of left and right earcups.}
\label{fig:layout}
\end{figure}

In addition, different from \textit{Look Once to Hear} \cite{veluri2024look}, which non-causally aggregates an entire enrollment utterance into a single global speaker embedding, our method estimates a \textit{frequency-aware speaker embedding} online during enrollment. 
Rather than collapsing frequency-dependent information into an utterance-level vector, the proposed embedding preserves speaker characteristics across frequency bins and can be updated causally as new enrollment frames arrive. 
This design allows speaker embedding learning to be tightly integrated with streaming TSE while avoiding a computationally expensive offline speaker-encoding stage.

Furthermore, we develop an efficient MC-TSE network tailored to this frequency-aware speaker embedding. 
Starting from causal TFGridNet, we remove the costly self-attention modules and retain lightweight recurrent modules.
To effectively exploit the proposed speaker embedding, we introduce a \textit{frequency-aware speaker gating} mechanism to adaptively modulate mixture representations with the frequency-aware speaker embedding.
The resulting system has small model size, computational cost, and run-time memory, while exhibiting strong TSE performance.

To validate the proposed algorithms, we further develop a prototype hearabe device with a web-based control interface (see Fig. \ref{fig:tse_device} and \ref{fig:layout}).
It enables SSE
%seamless speaker enrollment
and subsequent TSE in noisy-reverberant multi-speaker conditions illustrated in Fig. \ref{fig:seamless_enrollment}.
% It enables a complete interaction flow in which a wearer naturally faces a conversational partner for only a few seconds, during which the speaker is implicitly enrolled on the fly, and the speaker can
%subsequently continue interacting while the system extracts that speaker even when the relative spatial configuration changes. 
% be subsequently extracted based on the enrolled speech characteristics.
% This design facilitates natural conversational interactions while meeting the real-time processing and computational efficiency requirements of resource-constrained hearable devices.
See a sound demo at {\href{https://rickltt.github.io/seamless\_tse}{https://rickltt.github.io/seamless\_tse/}.

\section{Related Work}
\label{sec:related}

We review related studies from three perspectives. 
%We first summarize existing TSE methods, with particular emphasis on how the target speaker is specified and represented. 
%We then review selective-listening systems on hearables and interaction mechanisms used to specify desired target sound sources. 
%Finally, we discuss speaker embedding methods and their relation to the proposed causal frequency-aware speaker embedding for seamless speaker enrollment.

\subsection{Auxiliary Cues for TSE}

TSE aims to recover the speech of a desired speaker from a mixture containing competing speech \cite{Zmolikova2023SPM}.
%A key distinction between TSE and blind speech separation \cite{Luo2019,yu2017permutation} is that TSE 
It relies on auxiliary cues to specify which source to extract.
%Depending on the form of this cue, 
%Depending on the cue, existing approaches can be broadly categorized into speaker-embedding-based, spatially guided, and multimodal methods \cite{qian2026multimodal}.
Among various cues, speaker embeddings and spatial information are commonly used.
Speaker-embedding-based methods commonly uses a pre-recorded enrollment utterance of the target speaker to extract a fixed-dimensional embedding, which is injected into the extraction network \cite{xu2026target,ling2026mc,zhang2025multi,chen23k_interspeech,wu2025ts}.
%This formulation allows the target speaker to be extracted independently of its instantaneous spatial location and has been widely adopted.
%Multi-channel systems can additionally exploit inter-channel spatial cues \cite{kataria21b_interspeech, markovic2025efficient} to improve discrimination between target and interfering sources \cite{ge2022spex,zhang2025doa}.
%such as inter-channel phase differences (IPDs) \cite{kataria21b_interspeech}, inter-channel level differences (ILDs) \cite{markovic2025efficient}, or learned spatial features,
%Instead of representing the target using a compact speaker embedding, recent studies have explored richer representations derived directly from the enrollment utterance. For example, embedding-free TSE \cite{zeng2025usef} uses frame-level reference features and cross-attention to retain more information from the enrollment speech rather than compressing it into a single utterance-level fixed-length embedding.Such approaches demonstrate that target-speaker conditioning can benefit from representations specifically optimized for extraction rather than conventional speaker-recognition embeddings.Nevertheless, these methods still generally assume that a separate reference utterance of the target speaker is available before extraction.
Another stream of research specifies the target speaker using spatial information,
%The target can be defined by its direction of arrival, location, or a spatial region, 
allowing the system to perform extraction without knowing the speaker identity in advance \cite{zhang2025doa,chi2025end,zhu2025ssdq,choi2025multichannel,elminshawi2023beamformer}.
%Speaker identity and spatial information 
These two methods can be combined.
For example, localized speaker extraction uses an enrolled speaker embedding together with spatial features to improve target discrimination \cite{ge2022spex}.
Spatially conditioned systems avoid explicit speaker registration, but their target definition is tied to location.
In contrast, speaker-embedding-based TSE permits the desired speaker to move after enrollment.

Our work bridges these two methods.
%formulations.
We exploit spatial cues only during a short enrollment stage to identify and enhance the frontal target speaker, and convert the enhanced speech into a speaker embedding for subsequent speaker-embedding-based TSE.
The spatial constraint is temporary.
Once enrollment is completed, extraction no longer depends on the target speaker remaining in a particular direction.

\subsection{Selective Hearing on Hearable Devices}

Recent advances in hearable computing have enabled \textit{selective hearing}, where wearers can actively determine which sources should remain audible.
%Traditional active noise cancellation suppresses environmental sounds without distinguishing among individual speakers, whereas intelligent hearables seek to manipulate the acoustic scene according to semantic, spatial, or speaker-specific wearer intent.
%Several systems have explored such selective-hearing interfaces.
% Semantic hearing systems allow wearers to preserve or suppress predefined categories of environmental sounds, while spatially controlled systems select sources according to their physical location.
For example, \textit{Sound Bubble} \cite{Chen2024SoundBubble} creates a wearer-centered listening region and preserves speech originating within a specified distance while suppressing speech and noise outside.
This formulation provides a spatial interface, but the selected sources are defined by their current positions rather than their identities.
Consequently, the desired speaker may cease to be selected after moving outside the specified region.
For speaker-specific hearing, \textit{Look Once to Hear} \cite{veluri2024look} introduces a natural enrollment interface in which the wearer briefly looks towards a desired speaker.
A binaural recording collected during this interaction is used to estimate the target speaker identity, after which the speaker can be extracted even when the wearer or target changes orientation.
This represents an important transition from explicit clean-speech enrollment towards interaction-driven speaker acquisition.
% However, its enrollment stage relies on a relatively computationally intensive non-causal network and produces an utterance-level global speaker embedding after processing the enrollment segment.

Our work follows the general principle that speaker selection should be integrated into natural human interaction, but focuses specifically on making this process suitable for streaming, resource-constrained hearables.
Rather than treating enrollment as an offline operation performed after collecting an entire utterance, we formulate seamless speaker enrollment as a causal streaming process.
% The target speech is enhanced and its speaker embedding is extracted simultaneously as the wearer interacts naturally with a frontal conversational partner.
% This design reduces both the computational burden and the separation between speaker enrollment and real-time target extraction.

%\subsection{Offline and Online Speaker Embeddings}
\subsection{Speaker Embeddings Extraction}

Speaker embeddings have been studied in speaker recognition and verification \cite{variani2014deep,Snyder2018xvector,desplanques2020ecapa}.
%Representative approaches such as d-vectors \cite{variani2014deep}, x-vectors \cite{Snyder2018xvector} and their subsequent variants \cite{desplanques2020ecapa} map variable-length speech segments into fixed-dimensional embeddings that characterize speaker identity.
%Modern speaker-embedding extractors
They are commonly extracted by using temporal pooling to aggregate frame-level features into an utterance-level embedding \cite{okabe18_interspeech}.
% These embeddings have also become a standard condition for TSE because they provide a compact embedding that is largely independent of linguistic content.
Speaker embeddings are widely used as conditioning cues in TSE, as they encode target-speaker information.
%, as they provide compact speaker embeddings that are largely independent of linguistic content.
Many speaker-embedding extractors are designed for offline processing: an entire utterance is first encoded and then pooled to produce an utterance-level embedding.
This formulation is suitable when a complete enrollment utterance is available beforehand, but is less desirable for interactive hearable applications where the target embedding should become available progressively as speech arrives.
Moreover, global pooling compresses speaker information across both time and frequency into a single vector, potentially discarding frequency-dependent characteristics that may be useful for TSE.
Meanwhile, online speaker modeling has been explored in streaming speaker diarization. 
Existing approaches extract speaker embeddings from incoming audio blocks and incrementally update speaker embeddings as additional speech arrives \cite{wang2024online,cheng2025sequence}.
More recently, frame-wise streaming diarization methods have employed causal speaker embedding encoders and online attractor decoders to dynamically refine speaker embeddings \cite{liang2024frame,liang2025ls}. 
These methods demonstrate the feasibility of incremental speaker modeling, but primarily focus on speaker diarization rather than using continuously estimated speaker embeddings for TSE.
%to condition target speaker extraction.

Our work develops a streaming frequency-aware speaker embedding specifically for seamless enrollment.
Instead of producing a single global embedding after the enrollment utterance has been fully observed, the proposed module causally accumulates speaker information as each frame arrives.
Temporal information is aggregated while the frequency dimension is retained, resulting in a frequency-dependent embedding that can be directly aligned with the T-F tensors inside the subsequent TSE network.
This formulation integrates enrollment speech enhancement, online speaker embedding extraction, and speaker-conditioned TSE within a unified low-complexity framework.

\section{Proposed Method}
\label{sec:method}

\begin{figure}
    \centering
    \includegraphics[width=1.0\linewidth]{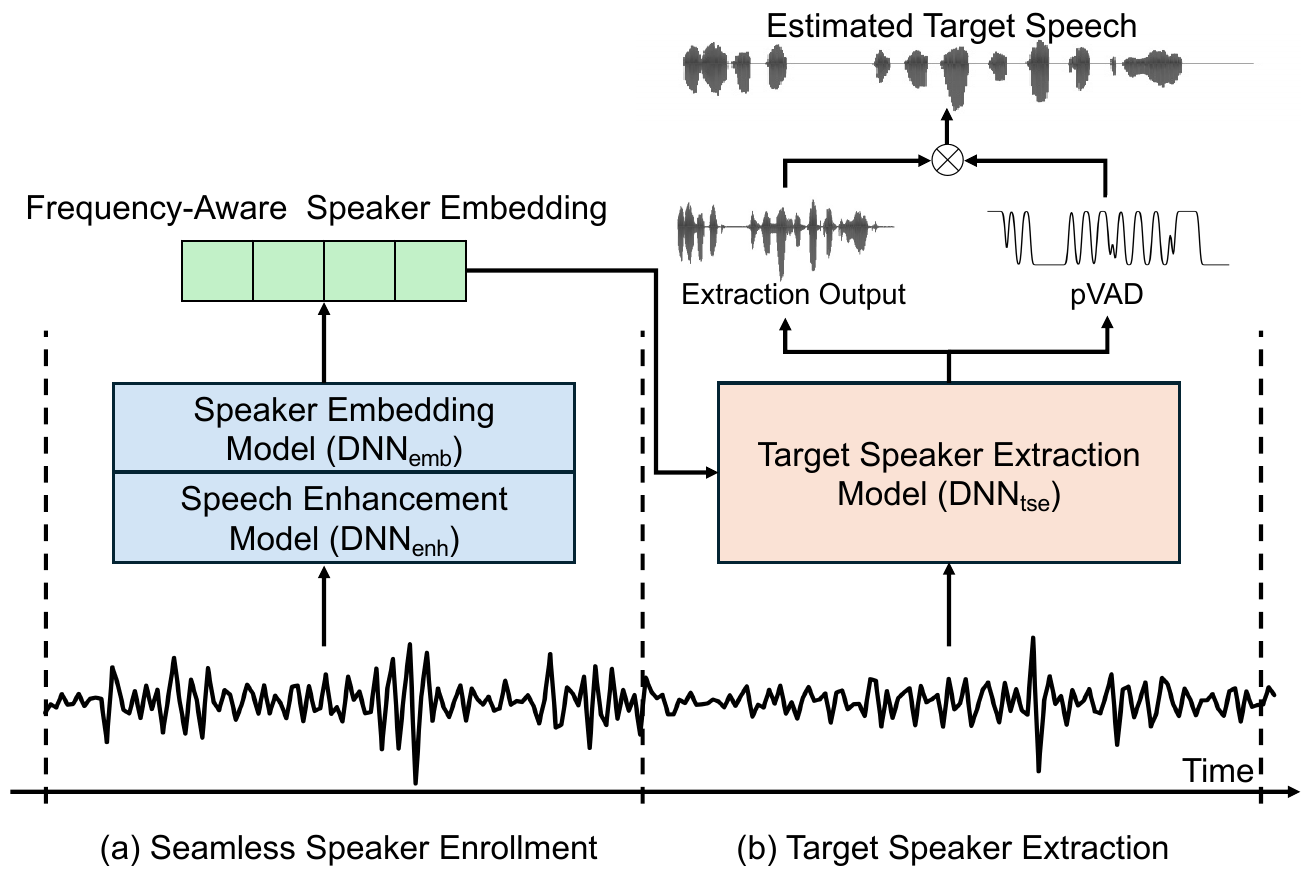}
    \caption{MC-TSE system with seamless speaker enrollment.}
    \label{fig:framework}
\end{figure}

%In this section, 
We describe our proposed MC-TSE system with SSE (denoted as MC-TSE-SSE), starting with a system overview, followed by lightweight real-time DNN architectures and loss functions.

% \subsection{System Overview}
\subsection{MC-TSE with SSE}
\label{sec:overview}

The proposed MC-TSE-SSE system (in Fig. \ref{fig:framework}) has two stages: \textit{SSE} and \textit{TSE}. 
In the SSE stage, we assume that the wearer naturally faces the target speaker for a few seconds, putting the target speaker inside a frontal angular range of $\pm 30^\circ$ while interfering speakers outside.
Compared with \textit{Look Once to Hear} \cite{veluri2024look}, which assumes a fixed frontal target direction at $0^\circ$, our system allows a wider frontal region.
It exploits this spatial prior to seamlessly establish the target speaker's identity without requiring a dedicated enrollment utterance. 
Once enrollment is completed, the TSE stage continuously extracts the enrolled speaker from subsequent mixtures, regardless of the speaker's spatial location.
% The first stage establishes the target speaker identity from a short period of natural interaction, while the second continuously extracts the enrolled speaker from subsequent multi-channel mixtures.
% During seamless speaker enrollment, the target speaker is assumed located inside a frontal angular region of $\pm30^\circ$, while interference speakers are assumed outside of this region. 
% Compared with \textit{Look Once to Hear} \cite{veluri2024look}, which assumes a fixed target direction at $0^\circ$, our formulation allows a much wider frontal region and does not require the wearer to explicitly record a dedicated enrollment utterance. 
% Moreover, the enrollment signal is processed causally and continuously: the speaker embedding is extracted simultaneously while the frontal target speech is enhanced.
% The resulting frequency-aware speaker embedding is accumulated online and becomes available immediately after the enrollment period.
% Let the $P$-channel noisy-enrollment mixture signal with $N_{\mathrm e}$ samples be

For SSE, let us denote the $P$-channel noisy-reverberant enrollment mixture with $N_{\mathrm e}$ samples as
$\mathbf y^{\mathrm e}
=
\mathbf s^{\mathrm e}
+
\mathbf n^{\mathrm e}
\in\mathbb R^{P\times N_{\mathrm e}}$,
where $\mathbf s^{\mathrm e}$ is the frontal target direct-path speech and $\mathbf n^{\mathrm e}$ all non-target signals (including interference speakers, reverberation, and noises). 
We transform it to T-F domain via short-time Fourier transform (STFT) as
%\begin{equation}
$\mathbf Y^{\mathrm e}
=
\operatorname{STFT}(\mathbf y^{\mathrm e})
\in
\mathbb C^{P\times T_{\mathrm e}\times F}$,
%\end{equation}
where $T_{\mathrm e}$ and $F$ are respectively the numbers of time frames and frequency bins.
Similarly, $\mathbf S^{\mathrm e}=\operatorname{STFT}(\mathbf s^{\mathrm e})$ denotes the target speech spectrum.
At each time frame $t\in\{1,\ldots,T_{\mathrm e}\}$, a causal speech enhancement network $\mathrm{DNN}_{\mathrm{enh}}$ estimates a magnitude mask to recover the frontal target speech magnitude spectrum at the reference microphone:
\begin{equation}
|\hat{\mathbf S}^{\mathrm e}_{0,t}|
=
\mathrm{DNN}_{\mathrm{enh}}
(
\mathbf Y^{\mathrm e}_{1:t}
)
\odot
|\mathbf Y^{\mathrm e}_{0,t}|
\in
\mathbb R^{F},
\end{equation}
where $\odot$ is element-wise multiplication and the first microphone (with index $0$) is designated as the reference microphone.
Following \cite{lin2021sparsely}, the enhancement network additionally performs frame-level personal voice activity detection (pVAD) for the frontal target speaker:
\begin{equation}
\hat{v}^{\mathrm e}_t
=
\mathrm{DNN}_{\mathrm{enh}}
(
\mathbf Y^{\mathrm e}_{1:t}
)
\in \{0,1\},
\end{equation}
which can be used to suppress residual non-target frames.
Each enhanced magnitude frame after pVAD is immediately fed to a causal speaker encoder $\mathrm{DNN}_{\mathrm{emb}}$, which updates a $2H$-dimensional speaker embedding for each frequency:
\begin{equation}
\mathbf E_t
=
\mathrm{DNN}_{\mathrm{emb}}
(
|\hat{\mathbf S}^{\mathrm e}_{0,1:t}|
\odot
\hat{v}^{\mathrm e}_t
)
\in
\mathbb R^{F\times 2H}.
\end{equation}
After the enrollment, $\mathbf E =\mathbf E_{T_{\mathrm e}}$ is used to condition subsequent TSE.
Starting from this point, the target is specified by its speaker embedding rather than spatial location, and hence no longer needs to remain inside the frontal region. 

Given a subsequent $P$-channel noisy-reverberant mixture
$\mathbf y^{\mathrm{mix}} = \mathbf s^{\mathrm{mix}} + \mathbf n^{\mathrm{mix}} \in \mathbb R^{P\times N_{\mathrm{mix}}}$, where $\mathbf s^{\mathrm{mix}}$ is the target direct-path speech and $\mathbf n^{\mathrm{mix}}$ non-target signals, and its STFT representation
$
\mathbf Y^{\mathrm{mix}}
=
\operatorname{STFT}
(
\mathbf y^{\mathrm{mix}}
)
\in
\mathbb C^{P\times T_{\mathrm{mix}}\times F}
$.
At each time frame $t\in\{T_{\mathrm e}+1,\ldots,T_{\mathrm e}+T_{\mathrm{mix}}\}$,
we employ a causal extraction network $\mathrm{DNN}_{\mathrm{tse}}$, conditioned on the extracted speaker embedding, to estimate a complex ratio mask \cite{Williamson2016}, which is then applied to estimate the target spectrum at the reference microphone:
\begin{equation}
\hat{\mathbf S}^{\mathrm{mix}}_{0,t}
=
\mathrm{DNN}_{\mathrm{tse}}
(
\mathbf Y^{\mathrm{mix}}_{T_{\mathrm e}+1:t},
\mathbf E
)
\odot
\mathbf Y^{\mathrm{mix}}_{0,t}.
\end{equation}
Similarly, the TSE network also performs pVAD:
\begin{equation}
\hat{v}_t^{\mathrm{mix}}
=
\mathrm{DNN}_{\mathrm{tse}}
(
\mathbf Y^{\mathrm{mix}}_{T_{\mathrm e}+1:t},
\mathbf E
)
\in\{0,1\},
\end{equation}
% which can be used to suppress residual non-target activity in the reconstructed signal. 
Then, inverse STFT (iSTFT) is applied to compute the time-domain signal:
%\begin{equation}
$\hat{\mathbf{s}}^{\mathrm{mix}}_{0,t}
=
\operatorname{iSTFT}
(
\hat{\mathbf S}^{\mathrm{mix}}_{0,t}
\odot
\hat{v}_t^{\mathrm{mix}}
)$.
%\end{equation}
%where $\hat{\mathbf V}$ is broadcasted along the frequency dimension.

%Notably, the enhanced enrollment signal can then be reconstructed using the estimated target magnitude spectrum together with the phase of the enrollment mixture at the reference microphone, followed by iSTFT.

%An important property of the proposed system is 
%Notice that the spatial constraint is imposed only during the short enrollment period. Once the speaker embedding is established, the subsequent extraction is conditioned by speaker identity and hence remains effective regardless of the target speaker's spatial location.

The three networks, $\mathrm{DNN}_{\mathrm{enh}}$, $\mathrm{DNN}_{\mathrm{emb}}$ and $\mathrm{DNN}_{\mathrm{tse}}$, are trained jointly in an end-to-end manner. 
The loss functions will be described later in Section \ref{sec:loss}.

\subsection{Frequency-Aware Speaker Embedding}
\label{sec:freqemb}

The proposed SSE mechanism converts a short period of natural interaction into a speaker embedding without requiring a pre-recorded enrollment utterance. 
The enrollment mixture is first enhanced, and then transformed to a frequency-aware speaker embedding (FreqEmb) in a causal, streaming manner, as shown in Fig. \ref{fig:freqemb}.

\begin{figure}%[h!]
    \centering
    \includegraphics[width=1.0\linewidth]{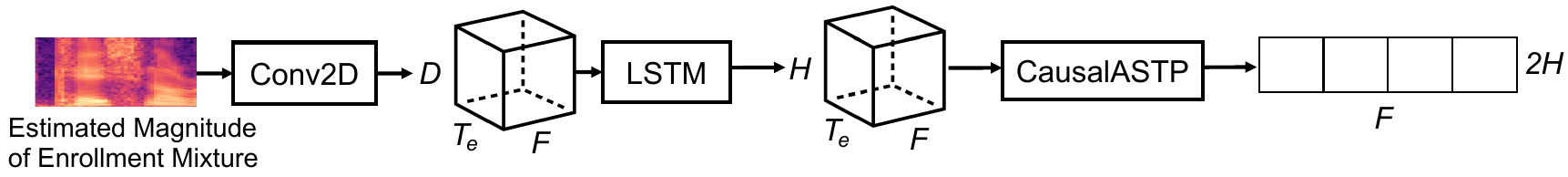}
    \caption{
    % Illustration of proposed (a) frequency-aware speaker embedding model; and (b) frequency-aware speaker gating.
    Illustration of frequency-aware speaker embedding.
    }
    \label{fig:freqemb}
\end{figure}

% \subsubsection{Frequency-Aware Speaker Embedding}

% The estimated target magnitude $|\hat{\mathbf S}^{\mathrm e}_{0,t}|$ is first processed by a causal Conv2D encoder to extract local T-F patterns, and then by a causal LSTM to model temporal dependencies:

The estimated target magnitude $|\hat{\mathbf S}^{\mathrm e}_{0,t}|$ is processed by a causal Conv2D encoder followed by an LSTM:
\begin{align}
\mathbf{h}_t
=
\operatorname{LSTM}
\big(\operatorname{Conv2D}
(
|\hat{\mathbf S}^{\mathrm e}_{0,t}|
)
\big)
\in \mathbb R^{F\times H}.
\end{align}
%where both operations are causal along the temporal dimension.
To compute a speaker embedding, existing methods typically perform attentive statistics pooling (ASTP) \cite{okabe18_interspeech} 
%on $\mathbf H$ 
to aggregate all frames of an utterance into a single global embedding \cite{okabe18_interspeech,lee2017multi,gao2019improving}.
Such an operation is incompatible with strictly streaming enrollment because future frames are needed to compute the statistics. 
We hence propose causal ASTP (CausalASTP), modifying ASTP to recursive statistics accumulation \cite{zhang22da_interspeech}.
Specifically, at each enrollment frame $t$,
% \in\{1,\ldots,T_{\mathrm e}\}$
the frequency-aware representation $\mathbf h_t \in \mathbb R^{F\times H}$ is used to compute unnormalized attention weights through a lightweight two-layer
%bottleneck
network:
\begin{equation}
\mathbf a_t
=
\exp\left(
\tanh\left(\mathbf h_t\mathbf W_1\right)
\mathbf W_2
\right)
\in \mathbb R^{F\times H},
\end{equation}
where $\mathbf W_1\in\mathbb R^{H\times D_a}$ and $\mathbf W_2\in\mathbb R^{D_a\times H}$ are linear projections.
Next, cumulative attention weights, and first- and second-order weighted statistics are recursively updated as
\begin{align}
\mathbf Z_t
&= \mathbf Z_{t-1}+\mathbf a_t,\\
\mathbf U_t^{(1)}
&= \mathbf U_{t-1}^{(1)}
+\mathbf a_t\odot\mathbf h_t,\\
\mathbf U_t^{(2)}
&= \mathbf U_{t-1}^{(2)}
+\mathbf a_t\odot\mathbf h_t^{2},
\end{align}
where $(\cdot)^{2}$ is element-wise squaring operation, and $\mathbf Z_0$, $\mathbf U_0^{(1)}$ and $\mathbf U_0^{(2)}$ are initialized to zeros.
The causal mean and standard deviation are computed by
\begin{align}
\boldsymbol\mu_t
&=
{\mathbf U^{(1)}_t}/{\mathbf Z_t},
\\
\boldsymbol\sigma_t
&=
\sqrt{
{\mathbf U^{(2)}_t}/{\mathbf Z_t}
-
\boldsymbol\mu_t^{2}
},
\end{align}
Since these statistics depend only on the current and previous frames, they can be updated recursively as new enrollment speech arrives.
After the final enrollment frame $T_{\mathrm e}$,
%the resulting statistics are reshaped back along the frequency dimension, and 
the frequency-aware speaker embedding is obtained as
\begin{equation}
\mathbf E
=
[
\boldsymbol\mu_{T_{\mathrm e}};
\boldsymbol\sigma_{T_{\mathrm e}}
]
\in
\mathbb R^{F\times 2H},
\end{equation}
% Unlike conventional speaker embeddings, $\mathbf E$ explicitly preserves speaker characteristics across frequency bins. 
% This frequency-dependent design is particularly suitable for subsequent TSE as the embedding can be easily aligned with the frequency dimension of the mixture representation.
which retains frequency-dependent speaker characteristics, unlike global speaker embeddings that aggregate information across frequency bins.
This design aligns with the frequency dimension of the mixture representation in the later TSE stage, providing frequency-specific identity cues to help distinguish target speech from interfering components.
%Moreover, it can help the causal TSE network distinguish target speech from interference within each frequency bin through the frequency-aware speaker gating mechanism described next.

\begin{figure}
    \centering
    \includegraphics[width=1.0\linewidth]{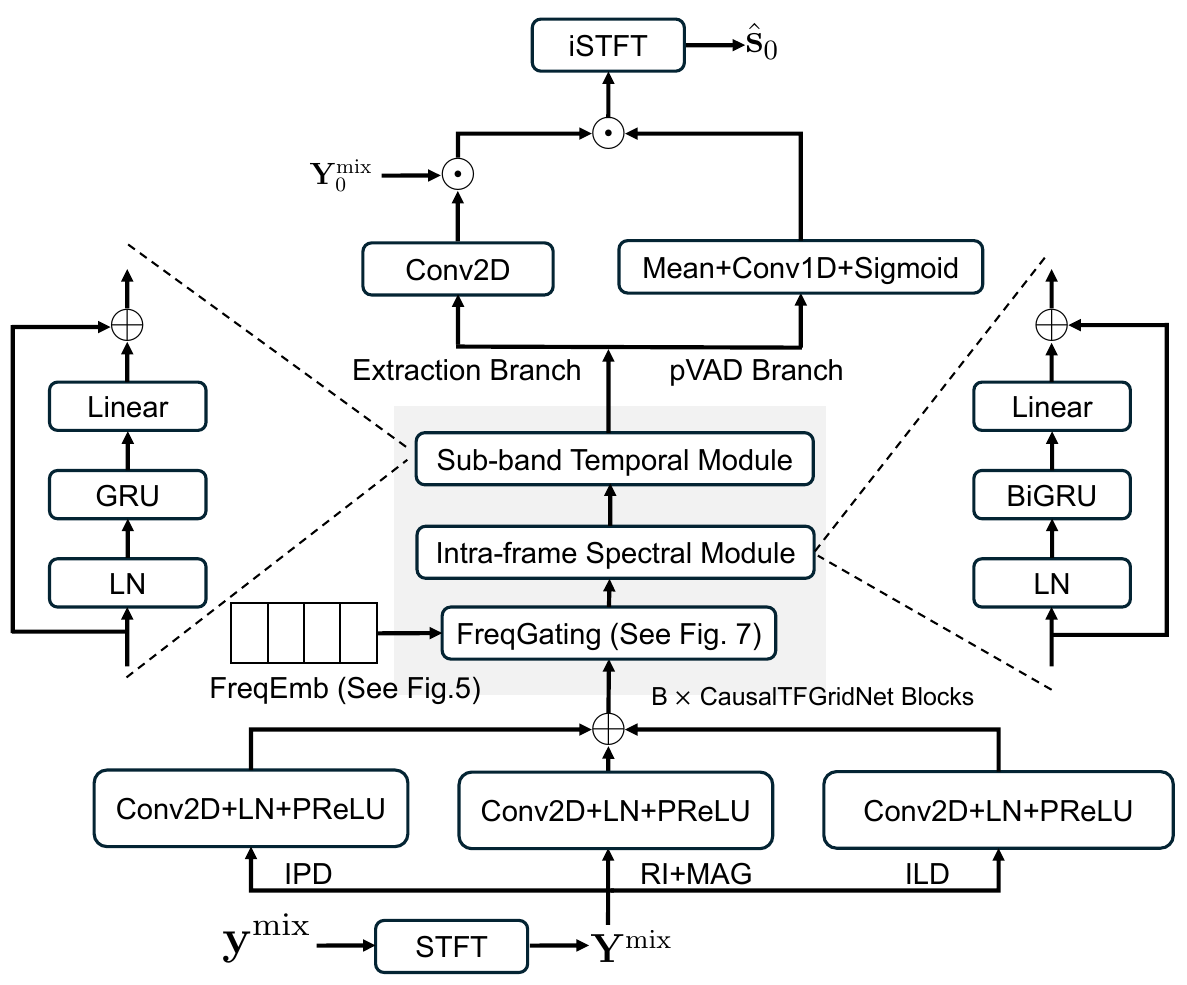}
    \caption{Architecture of CausalTFGridNet for TSE. For SSE, both FreqEmb and FreqGating are omitted.}
    \label{fig:causaltfgridNet}
\end{figure}

\subsection{Lightweight Real-Time DNN Architectures}
\label{sec:causaltfgridnet}

For streaming SSE and TSE, we use a lightweight real-time network, CausalTFGridNet (see Fig. \ref{fig:causaltfgridNet}), which is adapted from TFGridNet \cite{Wang2023TFGridNet} to satisfy the computational and memory constraints of hearable devices.
This section describes the input features, speaker-embedding conditioning mechanisms, and DNN architectures.

\subsubsection{Input Features}

Given a multi-channel multi-speaker mixture, we extract spectral and spatial features: the real and imaginary (RI) components of all microphone signals, magnitude (MAG) of the reference microphone signal, and inter-channel level and phase differences (ILD/IPD) \cite{Wang2018combiningspectralspatial, Tan2022NSF}. 
%Specifically, 
The RI and MAG features are formed as
\begin{equation}
\mathbf X_{\mathrm{RI+MAG}}
=
\left[
\mathcal{R}(\mathbf Y^{\mathrm{mix}}),
\mathcal{I}(\mathbf Y^{\mathrm{mix}}),
|\mathbf Y_{0}^{\mathrm{mix}}|
\right]
\in
\mathbb R^{(2P+1)\times T_{\mathrm{mix}}\times F},
\end{equation}
where $\mathcal{R}(\cdot)$, $\mathcal{I}(\cdot)$, and $\left|\cdot\right|$ respectively extract the real, imaginary and magnitude components.
%of a complex spectrogram.
%To exploit spatial information, w
ILD and IPD features are computed over pre-defined ordered microphone pairs. 
As shown in Fig. \ref{fig:layout}, the microphone array has $8$ microphones, with $4$ mounted on each earcup, and each earcup has a center microphone.
For a microphone pair $(i,j)$, where $i,j\in\{0,\ldots,7\}$ and $i\neq j$, the ILD and IPD are defined as
\begin{align}
\operatorname{ILD}_{ij}
&=
\log_{10}
({
|Y^{\mathrm{mix}}_{i}|
}/{
|Y^{\mathrm{mix}}_{j}|
}),
\\
\operatorname{IPD}_{ij}
&=
\angle Y^{\mathrm{mix}}_{i}
-
\angle Y^{\mathrm{mix}}_{j},
\end{align}
For our $8$-microphone array, the IPD pair set is defined as
\begin{equation}
\mathcal E_{\mathrm{IPD}}
=
\{
(1,4),
(2,4),
(3,4),
(5,0),
(6,0),
(7,0),
(0,4)
\},
\end{equation}
and ILD pair set
\begin{equation}
\mathcal E_{\mathrm{ILD}}
=
\mathcal E_{\mathrm{IPD}}
\cup
\{
(1,0),
(2,0),
(3,0),
(5,4),
(6,4),
(7,4)
\}.
\end{equation}
The pairs are selected using microphones $0$ and $4$ as reference anchors on each earcup. 
For IPD, $7$ cross-earcup pairs are used.
For ILD, $6$ additional within-side pairs are included.
This selection provides both cross- and within-side spatial cues without enumerating all microphone pairs.
With the microphone pairs, the ILD features are stacked as
\begin{equation}
\mathbf X_{\mathrm{ILD}}
=
\{
\operatorname{ILD}_{ij}
\}_{(i,j)\in\mathcal E_{\mathrm{ILD}}}
\in
\mathbb R^{|\mathcal E_{\mathrm{ILD}}|\times T_{\mathrm{mix}}\times F},
\end{equation}
and IPD features as
\begin{equation}
\mathbf X_{\mathrm{IPD}}
=
\{
\cos(\operatorname{IPD}_{ij}),
\sin(\operatorname{IPD}_{ij})
\}_{(i,j)\in\mathcal E_{\mathrm{IPD}}}
\in
\mathbb R^{2|\mathcal E_{\mathrm{IPD}}|\times T_{\mathrm{mix}}\times F},
\end{equation}
The features are processed by different Conv2D encoders and then fused into a unified T-F representation.
This combination of features enables the network to jointly exploit spectral and spatial cues for SSE and TSE.

\begin{figure}%[H]
    \centering
    \includegraphics[width=1.0\linewidth]{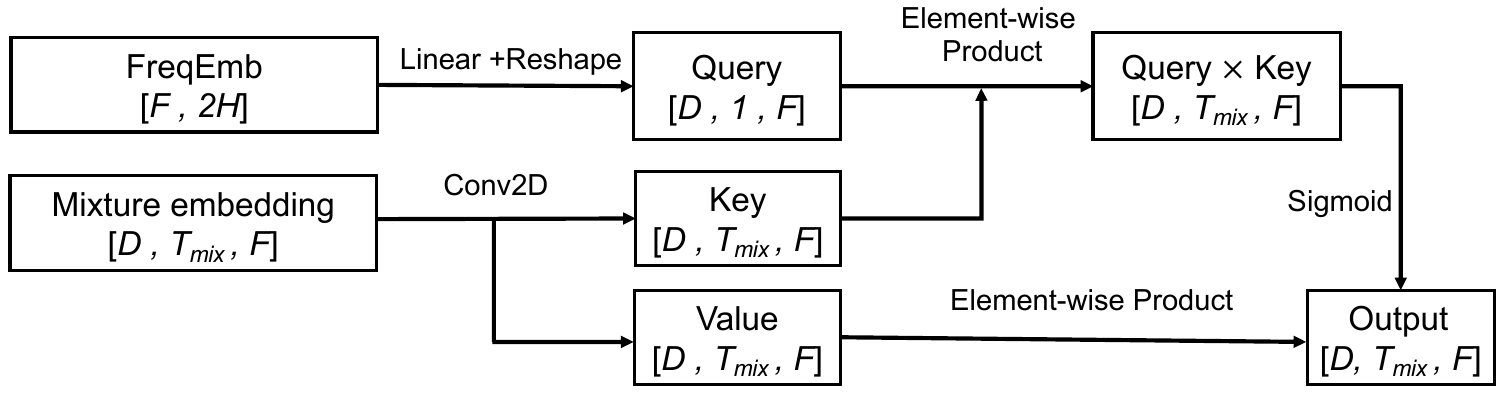}
    \caption{
    % Illustration of proposed (a) frequency-aware speaker embedding model; and (b) frequency-aware speaker gating.
    Illustration of frequency-aware speaker gating.
    }
    \label{fig:freqgate}
\end{figure}

% \subsubsection{Frequency Attention}
\subsubsection{Frequency-Aware Speaker Gating}

To incorporate the frequency-aware speaker embedding into the TSE network, we introduce a frequency-aware conditioning module, termed FreqGating, as illustrated in Fig. \ref{fig:freqgate}.
Let
$
\mathbf M_i
=
\mathcal{F}_i(\hat{\mathbf M}_{i-1})
\in
\mathbb R^{D\times T_{\mathrm{mix}}\times F}
$
denote the intermediate T-F representation produced by the $i$-th TSE network block $\mathcal F_i$, where $\hat{\mathbf M}_{i-1}$ is the speaker-conditioned output of the preceding block.
The frequency-aware speaker embedding $\mathbf E \in \mathbb R^{F\times 2H}$ is first projected to feature dimension $D$ to construct a frequency-dependent query:
\begin{equation}
\mathbf Q_i
=
\phi_i^Q(\mathbf E)
\in \mathbb R^{D\times 1\times F}.
\end{equation}
Meanwhile, the mixture representation $\mathbf M_i$ is transformed into key and value representations:
\begin{align}
\mathbf K_i
&=
\phi_i^K(\mathbf M_i)
\in \mathbb R^{D\times T_{\mathrm{mix}}\times F},\\
\mathbf V_i
&=
\phi_i^V(\mathbf M_i)
\in \mathbb R^{D\times T_{\mathrm{mix}}\times F},
\end{align}
where $\phi_i^Q$, $\phi_i^K$, and $\phi_i^V$ denote lightweight Conv2D projections.
The speaker-conditioned output is obtained as
\begin{equation}
\hat{\mathbf M}_i
=
\sigma
(
\mathbf Q_i
\odot
\mathbf K_i
)
\odot
\mathbf V_i
\in \mathbb R^{D\times T_{\mathrm{mix}}\times F},
\end{equation}
where $\sigma(\cdot)$ is the sigmoid function.
%and $\odot$ denotes element-wise multiplication.
All operations are applied independently at each time frame, preserving causality.
%the causality of the TSE network.
The proposed conditioning module enables the enrolled speaker embedding to selectively modulate the mixture features across frequency bins using only lightweight convolutional projections and element-wise operations.

\subsubsection{CausalTFGridNet}

To enable causal streaming inference, the temporal modeling components of the original TFGridNet are modified in three aspects.
First, we replace the LSTM modules with GRUs \cite{cho2014learning} and employ a unidirectional GRU for temporal modeling, such that the output at each frame depends only on the current and previous frames. 
The spectral modeling branch employs a bidirectional GRU because its operation is restricted to frequency bins within the same time frame.
Second, we remove the global normalization, self-attention, and unfolding operations in the original TFGridNet, and replace transposed convolutions with Conv2D layers.
Third, we reduce the T-F embedding dimension, GRU hidden size, and number of CausalTFGridNet blocks.
These modifications substantially reduce the model size and computational cost while retaining the modeling capability required for MC-TSE-SSE in our experiments.

\subsection{Loss Functions and Training Strategies}
\label{sec:loss}

% The enrollment-stage speech enhancement
The three networks
%seamless speaker enrollment network, causal speaker encoder, and TSE network
are jointly optimized in an end-to-end manner. 
For SSE, we employ an $L_1$ loss between power-compressed estimated and target magnitudes:
\begin{align}
\mathcal L_{\mathrm{enh}} =
\lambda_{\mathrm{mag}}
\left\|
% \hat{\mathbf A}_0^{0.3}
|\hat{\mathbf S}^{\mathrm e}_0|^{0.3}
-
% \mathbf A_{0}^{0.3}
|\mathbf S^{\mathrm e}_0|^{0.3}
\right\|_1
+
\lambda_{\mathrm{pvad}}
\mathcal{L}_{\mathrm{pvad}}^{\mathrm{e}}
.
\label{eq:enh_loss}
\end{align}
%where $|\mathbf S^{\mathrm e}_0|$ denotes the ground-truth magnitude spectrum of the target speech at the reference microphone.
For TSE, we jointly optimize a magnitude reconstruction loss and a weighted SI-SNR (SI-SNRw) \cite{lin2021sparsely} loss:
\begin{align}
\mathcal L_{\mathrm{tse}}\label{eq:tse_loss}
&=
\lambda_{\mathrm{mag}}
\mathcal L_{\mathrm{mag}}
+
\lambda_{\mathrm{sisnr}}
\mathcal L_{\mathrm{SI\text{-}SNRw}}
+
\lambda_{\mathrm{pvad}}
\mathcal{L}_{\mathrm{pvad}}^{\mathrm{mix}}
, \\
\mathcal L_{\mathrm{mag}}
&=
\left\|
|\hat{\mathbf S}^{\mathrm{mix}}_0|^{0.3}
-
|\mathbf S^{\mathrm{mix}}_{0}|^{0.3}
\right\|_1, \\
\mathcal L_{\mathrm{SI\text{-}SNRw}}
&=
-
\operatorname{SI\text{-}SNRw}
\left(
\hat{\mathbf s}^{\mathrm{mix}}_0,
\mathbf{s}^{\mathrm{mix}}_{0}
\right)
,
\end{align}
% where $\lambda_{\mathrm{mag}}=5.0$ and $\lambda_{\mathrm{sisnr}}=1.0$ throughout training.
where $\lambda_{\mathrm{mag}}$, $\lambda_{\mathrm{sisnr}}$ and $\lambda_{\mathrm{pvad}}$ are weighting terms.
%balance the contributions of the two loss terms.
%To reduce the dominance of high-energy spectral components, spectral compression with an exponent of $0.3$ is applied to both the enrollment enhancement and TSE magnitude-spectrum reconstruction losses.
Following \cite{lin2021sparsely}, a pVAD objective is additionally used to encourage the system to retain only the target speaker's active regions:
\begin{equation}
\mathcal L_{\mathrm{pvad}}^{(\cdot)}
=
-\frac{1}{T_{(\cdot)}}
\sum_{t=1}^{T_{(\cdot)}}
\left[
v_t^{(\cdot)}\log\hat{v}_t^{(\cdot)}
+
(1-v_t^{(\cdot)})\log(1-\hat{v}_t^{(\cdot)})
\right],
\end{equation}
where $(\cdot)\in\{\mathrm e,\mathrm{mix}\}$, $v_t^{(\cdot)}\in\{0,1\}$ is the target-speaker activity label and $\hat v_t^{(\cdot)}\in[0,1]$ predicted probability.
The overall training loss is
$
% \begin{equation}
\mathcal L_{\mathrm{overall}}
=
\lambda_{\mathrm{enh}}
\mathcal L_{\mathrm{enh}}
+
\lambda_{\mathrm{tse}}
\mathcal L_{\mathrm{tse}}
% +
% \lambda_{\mathrm{vad}}
% \mathcal L_{\mathrm{vad}}
,
% \end{equation}
$
% where $\lambda_{\mathrm{enh}}=1.0$, $\lambda_{\mathrm{tse}}=1.0$, and $\lambda_{\mathrm{vad}}=5.0$ control the relative contributions of the three objectives. 
where $\lambda_{\mathrm{enh}}$ and $\lambda_{\mathrm{tse}}$ are weighting terms.
%control the relative contributions of the three objectives. 

To improve robustness against incorrect target extraction, we construct target-absent training examples, where the enrolled speaker does not appear in the subsequent mixture.
We further employ hard negative sampling (HNS) \cite{robinson2020contrastive}, which preferentially selects interference speakers with high speaker-embedding similarity to the enrolled target.
By exposing the model to acoustically similar non-target speakers, HNS can encourage more reliable speaker discrimination and reduces erroneous extraction when the target is absent.

\section{Experimental Setup}
\label{sec:setup}

%We describe
%the experimental setup, including 
This section describes the datasets, hearable prototype, baselines, evaluation metrics, and implementation details.

% We adopt a two-stage training strategy with on-the-fly dynamic mixing.
% The model is first trained on simulated mixtures until convergence and is then fine-tuned using a co-learning strategy \cite{wang2025superm2m}, in which simulated mixtures and dynamically remixed real-recorded samples are drawn with equal probability.

\subsection{Datasets}

We validate our proposed MC-TSE-SSE system based on simulated and real-recorded datasets.
We adopt a two-stage training strategy with on-the-fly dynamic mixing.
In the first stage, the model is trained on simulated mixtures until convergence.
In the second stage, we leverage a co-learning strategy \cite{wang2025superm2m} which additionally incorporates real-recorded data in training to mitigate the mismatch between simulated and real-world conditions.

For simulated data, clean speech is sampled from LibriSpeech \cite{panayotov2015librispeech}, where \textit{train-clean-\{100,360\}} are used for training, \textit{dev-clean} for validation, and \textit{test-clean} for testing.
We use COMSOL \cite{COMSOLMultiphysics} to simulate $50,000$ acoustic rooms with the binaural hearable geometry shown in Fig. \ref{fig:layout}.
Each room impulse response (RIR) is convolved with the corresponding head-related transfer function (HRTF) to model head-shadowing effects. 
During mixture generation, target and interference speakers are convolved with the RIRs corresponding to their sampled spatial locations to obtain reverberant multi-channel signals.
The direct-path target signal at the reference microphone is used as the training target.
For each training sample, the number of interference speakers is randomly sampled from $\{1,2\}$, while the number of background noise sources \cite{Wichern2019} is sampled from $\{0,1\}$.
% The source signals are dynamically remixed on the fly with randomly sampled signal-to-noise ratio (SNR).
%An example simulated acoustic room is shown in Fig. \ref{fig:topdown}.
For simulated mixtures, the reverberant target, interfering speech, and noise are scaled according to randomly sampled signal-to-noise ratio (SNR) in the range of $-5$ to $10$ dB and summated to form the final multi-channel mixture. 
% More specifically, when both interfering speech and noise are present, the noise is first scaled relative to the interfering speech using a randomly sampled SNR.
% The resulting interference-noise signal is then scaled with respect to the target speech using another independently sampled SNR before being added to the reverberant target.
% When only noise or interfering speech is present, the available undesired component is directly scaled relative to the target.
%This dynamic mixing procedure generates a new acoustic setting for each training mixture.

%\begin{figure}
%    \centering
%    \includegraphics[width=0.7\linewidth]{figs/topdown_example.pdf}
%    \caption{Top-down view of an example simulated room.
%    %showing the head position, target source, enrollment source, and interference speakers.
%    }
 %   \label{fig:topdown}
%\end{figure}

% To use hard negative sampling, a speaker similarity matrix is constructed.
% For each speaker from LibriSpeech, we randomly sample $10$ utterances and extract a speaker embeddings using a pre-trained ECAPA-TDNN model.
% The similarity between two speakers is computed by averaging $100$ pairwise cosine similarities between their respective utterance embeddings.
% Speakers with higher similarity are preferentially selected as interference speakers to construct challenging target-absent mixtures.

% (10 x 4 x 8 x 90) / 3600 = 8 hours

In addition to simulated data, we collect $\sim$$8$ hours of real-recorded speech using the prototype device shown in Fig. \ref{fig:tse_device}.
The recordings involve $10$ wearers ($6$ male and $4$ female) and are collected over $2$ recording sessions, each with $5$ wearers.
For each wearer, the other $4$ speakers are individually recorded at $8$ spatial locations, covering the front, back, left, and right directions at distances of $0.5$ and $1.75$ m.
We collect $\sim$$90$ seconds of speech for each speaker-location combination.
Environmental noise is also recorded for each wearer in real-world environments, including a cafeteria and a coffee shop.

The recordings from the first session are used for co-learning together with simulated data, while those from the second are reserved for testing.
For real-recorded mixtures, the single-speaker recordings are dynamically mixed on the fly by randomly selecting a target speaker and an enrollment speech, $0$--$2$ interference speakers from different spatial locations, and an optional environmental noise, following the same mixing strategy and SNR range as simulated mixtures.

For pVAD, frame-level speech activity labels are obtained by using the \textit{Silero} toolkit \cite{SileroVAD}.
%The resulting activity decisions are used as target-speaker VAD labels for training the pVAD branch.

As listed in Table \ref{tab:test_conditions}, to validate the effectiveness of our two-stage (enrollment and extraction) MC-TSE-SSE system, we construct $6$ test sets for each stage.
In detail, $6$ enrollment enhancement (EE) test sets, denoted EE$_0$--EE$_5$, and $6$ TSE test sets, denoted TSE$_0$--TSE$_5$.
The EE test sets are used to evaluate the enhanced enrollment speech estimated by the enrollment network.
The TSE test sets are then used in the second stage to evaluate extraction performance under different acoustic conditions.
Specifically, EE$_0$--EE$_4$ contain a frontal target speaker within $\pm30^\circ$ with varying numbers of non-frontal interferers and background noise, while EE$_5$ represents target-absent conditions. 
Similarly, TSE$_0$--TSE$_4$ evaluate target-present extraction under different combinations of interference speakers and noise, ranging from target-only speech to the challenging case with two interferers and noise. 
TSE$_5$ evaluates target-absent conditions, where the enrolled speaker is not present in the mixture.
Each test sets consists of $300$ $8$-channel mixtures, each lasting $6$ seconds.

\begin{table*}[t]
\fontsize{7}{8}\selectfont
\centering
\caption{
Test conditions for EE (EE$_0$--EE$_5$) and TSE (TSE$_0$--TSE$_5$).
During enrollment stage, the target speaker, when present, is located inside the frontal $\pm 30^\circ$ region, while interference speakers are outside.
Target absent: the target speaker is absent from the mixture, which means all speakers in the mixture are interferers.
}
\label{tab:test_conditions}
\setlength{\tabcolsep}{6pt}
\begin{tabular}{cccccc}
\toprule
Stage & Test Set & Target speaker & \#Interference speakers & \#Noises & Description \\
\midrule
\multirow{6}{*}{Enrollment}
& EE$_0$ & Present & $1$ & $1$ & Frontal target, one non-frontal interferer, and noise \\
& EE$_1$ & Present & $1$ & $0$ & Frontal target and one non-frontal interferer \\
& EE$_2$ & Present & $0$ & $1$ & Frontal target and noise \\
& EE$_3$ & Present & $0$ & $0$ & Frontal target alone \\
& EE$_4$ & Present & $2$ & $1$ & Frontal target, two non-frontal interferers, and noise \\
& EE$_5$ & Absent  & $0$--$2$ & $0$--$1$ & No frontal target, up to two non-frontal interferers and noise \\
\midrule
\multirow{6}{*}{Extraction}
& TSE$_0$ & Present & $1$ & $1$ & Target, one interferer, and noise \\
& TSE$_1$ & Present & $1$ & $0$ & Target and one interferer \\
& TSE$_2$ & Present & $0$ & $1$ & Target and noise \\
& TSE$_3$ & Present & $0$ & $0$ & Target alone \\
& TSE$_4$ & Present & $2$ & $1$ & Target, two interferers, and noise \\
& TSE$_5$ & Absent  & $0$--$2$ & $0$--$1$ & Target absent, up to two interferers and noise \\
\bottomrule
\end{tabular}
\end{table*}

\begin{table*}[t]
\fontsize{7}{8}\selectfont
    \centering
    \sisetup{
        round-mode=places,
        round-precision=2,
        table-number-alignment=center,
        detect-weight=true,
        detect-inline-weight=math
    }
    \caption{
    Model size and computational cost of different DNN backbones.
    %, computed at $16$kHz using STFT with $20$ ms window size and $10$ ms hop. 
    $\mathrm{DNN}_{\mathrm{enh\&emb}}$ is used for EE, while $\mathrm{DNN}_{\mathrm{tse}}$ for TSE. 
    Run-time tensor memory of TSE is measured in megabytes (MB) during streaming inference.
    }
    \label{tab:model_params}
    \setlength{\tabcolsep}{4pt}
    \begin{tabular}{
    l
    l
    c
    S[table-format=1.2] % Params
    S[table-format=2.2] % GMacs
    S[table-format=1.2] % Model Memory
    S[table-format=1.2] % Memory
    }
    \toprule
    \multirow{2}{*}{System} & \multirow{2}{*}{DNN} & \multirow{2}{*}{Causal?} & {\multirow{2}{*}{\#params (M)}}  & {\multirow{2}{*}{GMACs/s}} & {Model} & {Run-time Tensor} \\
    & & & & & {Memory (MB)} & {Memory of TSE (MB)} \\
    \midrule
    {LookOnceToHear-V$1$}   & $\mathrm{DNN}_{\mathrm{enh\&emb}}$ & \xmark & 0.757 & 1.05 & 2.886 & {--} \\
    {LookOnceToHear-V$1$}   & $\mathrm{DNN}_{\mathrm{tse}}$ & \cmark & 0.925 & 1.071 & 3.526 & 10.318 \\
[0.75ex]\hdashline\noalign{\vskip 0.75ex}
    MC-TSE-SSE-V$1$ (CausalTFGridNet + FreqEmb)  & $\mathrm{DNN}_{\mathrm{enh\&emb}}$ & \cmark  & 0.120 & 1.053 & 0.3756 & {--} \\
    MC-TSE-SSE-V$1$ (CausalTFGridNet + FreqGating)   & $\mathrm{DNN}_{\mathrm{tse}}$ & \cmark & 0.11 & 0.935 & 0.419 & 1.178  \\
    \midrule
    {LookOnceToHear-V$2$}  & $\mathrm{DNN}_{\mathrm{enh\&emb}}$ & \xmark & 4.02 & 21.79 & 15.33 & {--}  \\
    {LookOnceToHear-V$2$}  & $\mathrm{DNN}_{\mathrm{tse}}$ & \cmark & 3.15 & 6.68 & 12.03 & 27.216 \\
[0.75ex]\hdashline\noalign{\vskip 0.75ex}
    MC-TSE-SSE-V$2$ (CausalTFGridNet + FreqEmb)  & $\mathrm{DNN}_{\mathrm{enh\&emb}}$ & \cmark  & 0.516 & 6.476 & 1.968 & {--} \\
    MC-TSE-SSE-V$2$ (CausalTFGridNet + FreqGating)   & $\mathrm{DNN}_{\mathrm{tse}}$ & \cmark 
    & 0.551 & 6.312 & 2.101 & 3.654  \\
    \bottomrule
    \end{tabular}
\end{table*}

\subsection{Hearable Prototype}

We build a hearable prototype, shown in Fig. \ref{fig:tse_device} and \ref{fig:layout}, to evaluate the proposed system.
The microphone array has $4$ microphones on each earcup. 
For the left earcup, microphone $0$ is located at the center and used as the reference, while $1$--$3$ are uniformly distributed around it on a circle with a radius of $2.8$ cm. 
The right earcup follows a similar geometry, with microphone $4$ at the center and $5$--$7$ distributed around it with the same spacing and radius.
The prototype is implemented using a Raspberry Pi $5$ connected to the microphone array via USB. 
Extracted target speech is played back through earphones using an external USB-to-$3.5$mm sound card. 
All enrollment and extraction models run on the Raspberry Pi, enabling real-time processing.

In addition, a web interface is developed to interact with the prototype.
The interface allows wearer to configure the enrollment length and input gain, enable or disable pVAD, and activate TSE. 
During operation, the wearer initiates a short enrollment period through the interface, after which the estimated speaker embedding is used for continuous TSE. 
This prototype demonstrates that the proposed SSE and TSE pipeline can be deployed as an end-to-end real-time system on an edge platform.

\subsection{Baselines}

% We compare our CausalTFGridNet with $3$ reproduced baselines: lightweight causal speech enhancement architectures, GTCRN \cite{Rong2024GTCRN} and TFSkiMNet \cite{li2025tf}, and \textit{Look Once to Hear} \cite{veluri2024look}. 
% GTCRN and TFSkiMNet are selected for their low complexity and causal architectures, making them suitable for comparison.
% GTCRN combines grouped temporal convolution and recurrent modeling for low-complexity speech enhancement, while TFSkiMNet performs efficient T-F modeling through interleaved temporal and sub-band processing.
% Since both GTCRN and TFSkiMNet employ equivalent rectangular bandwidth (ERB) for frequency compression, we directly condition the mixture embedding by adding the frequency-aware speaker embedding.
We compare our MC-TSE-SSE with \textit{Look Once to Hear} \cite{veluri2024look}. 
Notably, the enrollment network in Look Once to Hear does not output enhanced speech but instead directly estimates speaker embeddings through knowledge distillation training \cite{hinton2015distilling}.
However, such an enrollment approach is not seamless in practical applications, especially on resource-constrained devices, as it relies on non-causal, offline rather than causal, online processing.
% Non-causal processing requires buffering enough speech frames, which introduces algorithmic latency incompatible with the real-time constraints of edge devices. 
% Its enrollment network employs the original non-causal TFGridNet \cite{Wang2023TFGridNet} to directly estimate speaker embeddings via knowledge distillation \cite{hinton2015distilling}, removing a DeConv2D layer without reconstructing the enhanced speech. 
To compare the performance of the enrollment stage, our reimplementation outputs both enhanced speech and speaker embeddings.
% we restore the DeConv2D layer to reconstruct the enhanced speech.
Furthermore, its extraction network is adapted from the original non-causal TFGridNet by replacing the non-causal cross-frame self-attention with a causal one and the inter-frame BiLSTM with a unidirectional LSTM, thereby enabling causality. 
For our reimplementation, we jointly train the enrollment and extraction networks of \textit{Look Once to Hear} using loss functions $\mathcal L_{\mathrm{enh}}$ and $\mathcal L_{\mathrm{tse}}$, respectively.
In addition, we also apply a cosine similarity loss between its estimated speaker embeddings and the reference embeddings extracted from clean enrollment speech by a pretrained d-vector model.

In detail, we implement two baseline variants using the code provided in the original paper \cite{veluri2024look}, denoted as \textbf{LookOnceToHear-\{V1,V2\}}.
The V$1$ variant limits computational costs to $\sim$$1.0$ GMACs/s for both the enrollment and extraction networks,  with TFGridNet configurations (please do not confuse these symbols with the ones defined in this paper) of $(D,B,H,I,J,L,E)=(16,2,16,4,1,4,4)$ for enrollment network and $(20,3,24,1,1,4,4)$ for extraction network.
The V$2$ variant strictly follows the original hyper-parameters \cite{veluri2024look}, with TFGridNet configurations of $(D,B,H,I,J,L,E)=(64,3,64,4,1,4,4)$ for enrollment network and $(64,3,64,1,1,4,4)$ for extraction network. 

For a fair comparison, we also implement two variants of the proposed MC-TSE-SSE, denoted as \textbf{MC-TSE-SSE-\{V1,V2\}}.
The V$1$ variant is also designed to reduce the computational costs to $\sim$$1.0$ GMACs/s, 
while V$2$ constrains the TSE network to have approximately the same computational cost as the original implementation of \textit{Look Once to Hear}.
% while V$2$ adopts the same embedding dimension of each T-F unit and hidden size of RNN as the original implementation of \textit{Look Once to Hear}.
Since our MC-TSE-SSE removes the self-attention module and unfolding operations, the hyper-parameters $I$, $J$, $L$ and $E$ of TFGridNet are not applicable.
For V$1$, the enrollment and extraction networks are configured with $(D,B,H)=(30,3,24)$ and $(30,3,30)$, respectively.
For V$2$, the corresponding configurations are $(64,3,64)$ and $(64,4,64)$, respectively.
The frequency-aware speaker embedding dimension per frequency bin is set to $32$ and $128$ for V$1$ and V$2$, respectively.
All systems use the same input features, and are trained with the same data and optimization strategy.
Their computational complexities are summarized in Table \ref{tab:model_params}.

\subsection{Evaluation Metrics}

We evaluate the proposed model on simulated and real-world test sets. 
For target-present scenarios (EE$_0$--EE$_4$ and TSE$_0$--TSE$_4$), the evaluation metrics include SDR \cite{Vincent2006a}, SI-SDR \cite{le2019sdr}, PESQ \cite{rix2001perceptual}, STOI \cite{taal2010short}, and DNSMOS \cite{reddy2021dnsmos}.
For target-absent scenarios (EE$_5$ and TSE$_5$), 
%where the target speaker is absent from the mixture,
%(i.e., all speakers in the mixture are interferers),
the output should be an all-zero signal.
The evaluation metric is \textit{energy suppression ratio} (ESR) \cite{ling2026mc}, defined as $10 \times \log_{10}(\|\mathbf{y}_0\|_2^2 / \|\hat{\mathbf{s}}_0\|_2^2)$, where $\mathbf{y}_0$ is the mixture signal at the reference microphone $0$ and $\hat{\mathbf{s}}_0$ the output.

\subsection{Implementation Details}

For STFT, the window size is $20$ ms, hop size $10$ ms, and the square root of Hann window is used as the analysis window.
% For simulated training, the mixtures are generated online to increase acoustic diversity.
% Specifically, for each training sample, a simulated room is dynamically sampled, and clean utterances are randomly selected from LibriSpeech.
% The selected speech signals are convolved with point-source RIRs sampled from the room to generate multi-channel reverberant target and interfering speech.
% Background noise is generated in the same manner using independently sampled source positions.
% The reverberant target, interfering speech, and noise are then scaled according to randomly sampled SNR in the range of $-5$ to $10$ dB and summed to form the final multi-channel mixture.
% More specifically, when both interfering speech and noise are present, the noise is first scaled relative to the interfering speech using a randomly sampled SNR.
% The resulting interference-noise signal is then scaled with respect to the target speech using another independently sampled SNR before being added to the reverberant target.
% When only noise or interfering speech is present, the available undesired component is directly scaled relative to the target.
% This dynamic mixing procedure generates a new acoustic setting for each training mixture.
%We use $16$ kHz sampling rate for all speech signals.
The sampling rate is $16$ kHz, resulting in $F=161$ frequency bins.
All models are trained for up to $100$ epochs with ADAM \cite{kingma2014adam}.
Each training epoch uses $20,000$ dynamically generated mixtures, and the validation set has $3,000$ fixed mixtures.
We use an initial learning rate of $5\times10^{-4}$, which is halved if the validation loss does not improve for $3$ consecutive epochs.
%, the learning rate is halved.
%reduced by a factor of $0.5$.
% The loss weights are set to $\lambda_{\mathrm{mag}}=5.0$ and $\lambda_{\mathrm{sisnr}}=1.0$ for $\mathcal{L}_{\mathrm{tse}}$, and $\lambda_{\mathrm{enh}}=1.0$, $\lambda_{\mathrm{tse}}=1.0$, and $\lambda_{\mathrm{pvad}}=5.0$ for $\mathcal{L}_{\mathrm{overall}}$.
The loss weights are set to $\lambda_{\mathrm{mag}}=1.0$ and $\lambda_{\mathrm{pvad}}=1.0$ for $\mathcal{L}_{\mathrm{enh}}$, and $\lambda_{\mathrm{mag}}=5.0$, $\lambda_{\mathrm{sisnr}}=1.0$, and $\lambda_{\mathrm{pvad}}=5.0$ for $\mathcal{L}_{\mathrm{tse}}$. 
For $\mathcal{L}_{\mathrm{overall}}$, loss weights are set to $\lambda_{\mathrm{enh}}=0.5$ and $\lambda_{\mathrm{tse}}=1.0$.

After convergence on simulated data, we further perform co-learning using both simulated and real-recorded data.
The model is initialized with the weights obtained from simulated-data training, and simulated and recorded samples are mixed at $1:1$ ratio during training.
For this stage, the learning rate is reduced to $10^{-4}$ to adapt the model to real acoustic conditions while preserving the knowledge learned from large-scale simulated data.

\begin{table*}[t]
\centering
\caption{
Performance comparison of V1 variants on simulated test sets, including EE and TSE results (SDR and SI-SDR in dB).
% Best is highlighted in blue, and second-best in orange.
}
\label{tab:sim_enroll_tse_results}
\fontsize{7}{8}\selectfont
\setlength{\tabcolsep}{4pt}
\renewcommand{\arraystretch}{1.08}
\sisetup{
round-mode=places,
round-precision=2,
table-number-alignment=center,
detect-weight=true,
detect-inline-weight=math
}
\begin{tabular}{
c 
c
S[table-format=2.1,round-precision=1] % SDR
S[table-format=-2.1,round-precision=1] % SI-SDR
S[table-format=1.2] % PESQ
S[table-format=1.3,round-precision=3] % STOI
S[table-format=1.2] % OVRL
c
S[table-format=2.1,round-precision=1] % SDR
S[table-format=-2.1,round-precision=1] % SI-SDR
S[table-format=1.2] % PESQ
S[table-format=1.3,round-precision=3] % STOI
S[table-format=1.2] % OVRL
}
\toprule
& \multicolumn{6}{c}{EE}
&
\multicolumn{6}{c}{TSE} \\
\cmidrule(lr){2-7}\cmidrule(l){8-13}
System & Test Set & {SDR} & {SI-SDR} & {PESQ} & {STOI} & {DNSMOS (OVRL)}
& Test Set
& {SDR} & {SI-SDR} & {PESQ} & {STOI} & {DNSMOS (OVRL)} \\
\midrule
Mixture & \multirow{3}{*}{EE$_0$} & 1.746 & -0.775 & 1.127 & 0.710 & 2.275
& \multirow{3}{*}{TSE$_0$} & 1.966 & -0.869 & 1.223 & 0.745 & 2.293 \\
LookOnceToHear-V$1$ & & 9.332 & 7.667 & 1.608 & 0.875 & 2.513 
& & 7.727 & 5.222 & 1.653 & 0.858 & 2.397 \\
%\rowcolor{blue!10}
MC-TSE-SSE-V$1$ & 
&  10.143 &  8.015 &  1.643 &  0.891 &  2.616
& & 10.713 & 9.521 & 2.124 & 0.917 & 2.633 \\
\midrule
Mixture & \multirow{3}{*}{EE$_1$} 
& 3.890 & 0.785 & 1.217 & 0.759 & 2.365
& \multirow{3}{*}{TSE$_1$} & 2.019 & -0.917 & 1.257 & 0.747 & 2.247 \\
LookOnceToHear-V$1$ & & 11.099 & 8.290 & 1.784 & 0.829 & 2.601 
& & 7.975 & 6.624 & 1.939 & 0.854 & 2.414 \\
%\rowcolor{blue!10}
MC-TSE-SSE-V$1$ & 
& 12.099 &  8.670 &   1.830 & 0.868  &  2.762
& & 10.189 & 10.401 & 2.183 & 0.905 & 2.61 \\
\midrule
Mixture & \multirow{3}{*}{EE$_2$} 
& 1.789 & -0.645 & 1.132 & 0.717 & 2.282
& \multirow{3}{*}{TSE$_2$} & 2.022 & -0.772 & 1.200 & 0.752 & 2.258 \\
LookOnceToHear-V$1$ & & 9.152 & 7.415 & 1.671 & 0.863 & 2.556 
& & 10.427 & 7.554 & 2.054 & 0.875 & 2.560 \\
%\rowcolor{blue!10}
MC-TSE-SSE-V$1$ & 
& 11.317 &  8.223 &  1.675 & 0.885 &  2.716
& & 12.19 & 10.65 & 2.26 & 0.931 & 2.75 \\
\midrule
Mixture & \multirow{3}{*}{EE$_3$}
& 3.948 & 0.974 & 1.232 & 0.767 & 2.363
& \multirow{3}{*}{TSE$_3$} & 7.89 & 3.29 & 1.55 & 0.844 & 2.38 \\
LookOnceToHear-V$1$ & & 10.943 & 8.153 & 1.843 & 0.892 & 2.526 
& & 12.668 & 10.170 & 2.425 & 0.916 & 2.688 \\
%\rowcolor{blue!10}
MC-TSE-SSE-V$1$ & 
&  11.298 &  8.926 &  1.873 & 0.913 & 2.643
& & 14.06 & 13.48 & 2.79 &  0.942 & 2.893 \\
\midrule
Mixture & \multirow{3}{*}{EE$_4$} 
& 2.055 & -0.707 & 1.133 & 0.715 & 2.265
& \multirow{3}{*}{TSE$_4$} & 1.99 & -0.59 & 1.21 & 0.726 & 2.255 \\
LookOnceToHear-V$1$ & &  9.129 & 7.288 & 1.570 & 0.866 & 2.424 
& & 7.966 & 6.620 & 1.837 & 0.855 & 2.380 \\
%\rowcolor{blue!10}
MC-TSE-SSE-V$1$ &
&  10.164 &  7.811 &  1.665 & 0.886 &  2.614 
& & 10.74 & 9.78 & 2.09 & 0.908 & 2.569 \\
\bottomrule
\end{tabular}
%\end{table*}

\vspace{0.1cm}

%\begin{table*}[t]
\centering
\caption{
Performance comparison of V1 variants on real-recorded test sets, including EE and TSE results (SDR and SI-SDR in dB).
% The best and second-best results are highlighted with blue and orange backgrounds, respectively.
% Best is highlighted in blue, and second-best in orange.
}
\label{tab:real_enroll_tse_results}
\setlength{\tabcolsep}{4pt}
\renewcommand{\arraystretch}{1.08}
\fontsize{7}{8}\selectfont
\sisetup{
round-mode=places,
round-precision=2,
table-number-alignment=center,
detect-weight=true,
detect-inline-weight=math
}
\begin{tabular}{
c
c
S[table-format=2.1,round-precision=1]
S[table-format=-2.1,round-precision=1]
S[table-format=1.2]
S[table-format=1.3,round-precision=3]
S[table-format=1.2]
c
S[table-format=2.1,round-precision=1]
S[table-format=-2.1,round-precision=1]
S[table-format=1.2]
S[table-format=1.3,round-precision=3]
S[table-format=1.2]
}
\toprule
& \multicolumn{6}{c}{EE}
& \multicolumn{6}{c}{TSE} \\
\cmidrule(lr){2-7}\cmidrule(l){8-13}
System & Test Set
& {SDR} & {SI-SDR} & {PESQ} & {STOI} & {DNSMOS (OVRL)}
& Test Set
& {SDR} & {SI-SDR} & {PESQ} & {STOI} & {DNSMOS (OVRL)} \\
\midrule

Mixture & \multirow{3}{*}{EE$_0$}
& 0.780 & 0.686 & 1.180 & 0.748 & 2.357
& \multirow{3}{*}{TSE$_0$}
& 1.288 & 1.225 & 1.290 & 0.798 & 1.994 \\

LookOnceToHear-V$1$ &  
& 7.705 & 6.432 & 1.561 & 0.825 & 2.489
& & 8.214 & 7.911 & 1.892 & 0.841 & 2.607 \\

%\rowcolor{blue!10}
MC-TSE-SSE-V$1$ &
& 9.358 & 8.850 & 1.719 & 0.876 & 2.556
& & 11.161 &  10.640 &  2.054 &  0.886 & 2.781 \\

\midrule

Mixture & \multirow{3}{*}{EE$_1$}
& 0.744 & 0.650 & 1.184 & 0.753 & 2.337
& \multirow{3}{*}{TSE$_1$}
& 0.628 & 0.551 & 1.285 & 0.767 & 2.026 \\
    
LookOnceToHear-V$1$ & 
& 7.514 & 6.213 & 1.447 & 0.813 & 2.436 
& & 6.427 & 6.141 & 1.953 & 0.847 & 2.443 \\

%\rowcolor{blue!10}
MC-TSE-SSE-V$1$ &
& 9.186 & 8.690 & 1.609 & 0.871 &  2.508
& & 10.416 &  9.921 & 2.116 & 0.883 & 2.661 \\

\midrule

Mixture & \multirow{3}{*}{EE$_2$}
& 0.076 & -0.018 & 1.167 & 0.727 & 2.359
& \multirow{3}{*}{TSE$_2$}
& 0.865 & 0.800 & 1.253 & 0.815 & 2.055 \\

LookOnceToHear-V$1$ &
& 6.859 & 5.683 & 1.407 & 0.790 & 2.422 
& & 11.120 & 10.665 & 2.027 & 0.861 & 2.790 \\

%\rowcolor{blue!10}
MC-TSE-SSE-V$1$ &
&  8.855 & 8.376 &  1.601 & 0.837 & 2.474
& & 13.377 & 12.826 & 2.299 &  0.890 & 2.930 \\

\midrule

Mixture & \multirow{3}{*}{EE$_3$}
& 0.353 & 0.259 & 1.193 & 0.730 & 2.333
& \multirow{3}{*}{TSE$_3$}
& 7.312 & 7.244 & 2.040 & 0.933 & 2.207 \\

LookOnceToHear-V$1$ & 
& 8.097 & 7.707 & 1.541 & 0.835 & 2.565 
& & 12.463 & 11.737 & 2.755 & 0.939 & 2.904 \\

%\rowcolor{blue!10}
MC-TSE-SSE-V$1$ &
&  8.911 & 8.449 &  1.611 & 0.859 & 2.637
& & 13.994 & 12.461 &  2.777 &  0.942 &  2.941 \\

\midrule

Mixture & \multirow{3}{*}{EE$_4$}
& 0.233 & 0.139 & 1.162 & 0.724 & 2.369
& \multirow{3}{*}{TSE$_4$}
& 0.593 & 0.492 & 1.290 & 0.771 & 1.964 \\

LookOnceToHear-V$1$ & 
& 6.906 & 6.479 & 1.493 & 0.817 & 2.458
& & 8.108 & 7.737 & 1.997 & 0.842 & 2.551  \\

%\rowcolor{blue!10}
MC-TSE-SSE-V$1$ &
& 7.645 & 7.276 & 1.554 & 0.849 & 2.466
& & 10.884 & 10.289 & 2.109 & 0.865 &  2.655 \\

\bottomrule
\end{tabular}
\end{table*}

% \vspace{0.1cm}

\begin{table}[t]
    \centering
   % \footnotesize
\sisetup{table-format=2.1,round-mode=places,round-precision=2,table-number-alignment=center,detect-weight=true,detect-inline-weight=math}
\fontsize{7}{8}\selectfont
    \caption{
    % Evaluation results on simulated and real-recorded test set (SSE$_5$\&TSE$_5$).
    ESR (dB) on simulated and recorded test sets (EE$_5$\&TSE$_5$).
    %Best and second-best results are respectively highlighted in blue and orange.
    }
    \label{tab:absent_results}
    \setlength{\tabcolsep}{5pt}
    \begin{tabular}{
    l
    S[table-format=2.1,round-precision=1] % ESR
    S[table-format=2.1,round-precision=1] % ESR
    S[table-format=2.1,round-precision=1] % ESR
    S[table-format=2.1,round-precision=1] % ESR
    }
    % \begin{tabular}{ccc}
    \toprule
     % & \multicolumn{4}{c}{{ESR (dB)}} \\
    \cmidrule(lr){2-5}
     % & {Simulated} & {Recorded} & {Simulated} & {Recorded} \\
     % System & {SSE$_5$} & {SSE$_5$} & {TSE$_5$} & {TSE$_5$} \\
     & \multicolumn{2}{c}{EE$_5$} & \multicolumn{2}{c}{TSE$_5$} \\
          \cmidrule(lr){2-3}\cmidrule(lr){4-5} 
     System & {Simulated} & {Recorded} & {Simulated} & {Recorded} \\
    \midrule
    % {GTCRN}                & 45.23 & 35.63 & 45.01 & 36.89 \\
    % {TFSkiMNet}            &  44.72 &  39.72 & 41.26 & 30.56 \\
    % {LookOnceToHear-V$1$}  & 39.76 & 43.15 & 53.21 & 58.47 \\
    {LookOnceToHear-V$1$} & 36.301 & 34.045 & 40.722 & 33.276 \\
    % {LookOnceToHear-V$2$}  & 52.30 &  46.88 &  55.56 & 70.80 \\
    %\rowcolor{blue!10}
    {MC-TSE-SSE-V$1$} & 41.18 & 37.81 &  51.28 &  42.22 \\
    % {CausalTFGridNet-V$2$} & 44.86 & 50.46 & 57.16 & 44.85 \\
    \bottomrule
    \end{tabular}
\end{table}

\section{Evaluation Results}
\label{sec:results}

\subsection{Overall Performance under Limited Computational Costs}

We compare the proposed MC-TSE-SSE with \textit{Look Once to Hear} under various conditions, as summarized in Table \ref{tab:test_conditions}. 
Both methods adopt a similar implicit speaker enrollment paradigm, however, \textit{Look Once to Hear} employs a non-causal, offline TFGridNet-based network.
Consequently, it relies on the complete enrollment speech before computing the speaker embedding. 
In contrast, our method performs speaker enrollment in a seamless, online manner and updates the speaker embedding as speech arrives.

To investigate the effectiveness of seamless online speaker enrollment compared with offline enrollment under noisy-reverberant conditions, we evaluate both EE performance and subsequent TSE performance of V$1$ variants (see Table \ref{tab:model_params}), limiting their computational costs to $\sim$$1.0$ GMACs/s.

\begin{table*}[t]
\centering
\caption{Ablation results of TSE on simulated test sets.
}
\label{tab:ablation}
\fontsize{7}{8}\selectfont
\setlength{\tabcolsep}{3.5pt}
\sisetup{
    round-mode=places,
    table-number-alignment=center,
    detect-weight=true,
    detect-inline-weight=math
}
\begin{tabular}{
    l
    S[table-format=2.1,round-precision=1]
    S[table-format=2.1,round-precision=1]
    S[table-format=1.2]
    S[table-format=1.3,round-precision=3]
    S[table-format=1.2]
    S[table-format=1.2,round-precision=1]
    S[table-format=2.1,round-precision=1]
    S[table-format=2.1,round-precision=1]
}
\toprule
& \multicolumn{6}{c}{TSE$_4$ (target-present)}
& \multicolumn{2}{c}{TSE$_5$ (target-absent)} \\
\cmidrule(lr){2-7}\cmidrule(lr){8-9}
System
& {SDR (dB)}
& {SI-SDR (dB)}
& {PESQ}
& {STOI}
& {DNSMOS (OVRL)}
& {SI-SDR $> 6$ dB (\%)}
& {ESR (dB)}
& {ESR $> 15$ dB (\%)} \\
\midrule
MC-TSE-SSE-V$1$
& 10.74 & \bfseries 9.78 & 2.09 & \bfseries 0.908  &  2.569 & 91.667 & \bfseries 51.278 & \bfseries 87.333 \\
\quad $-$ pVAD
& 10.344 & 8.776 & 2.027 & 0.897 & 2.543 & 89.333 & 13.643 & 32.333 \\
\quad $-$ HNS
& 11.144 & 9.241 &  2.098 & 0.903 & \bfseries 2.619 & \bfseries 93.000 & 31.965 & 62.000 \\
\quad $-$ IPD \& ILD
& 9.722 & 8.767 & 2.038 & 0.881 & 2.533 &  92.667 & 42.582 &  82.667 \\
\quad $-$ SI-SNR scaling
& 10.289 & 8.105 & 1.977 & 0.887 & 2.499 & 87.000 & 42.909 & 74.667 \\
\quad $-$ Spectral L$1$ loss
& 10.790 & 8.842 & 2.038 & 0.898 & 2.543 & 91.333 &  50.918 & 79.667 \\
\quad $-$ Spectral compression of L$1$ loss
& \bfseries 11.222 &  9.284 & \bfseries 2.112 &  0.904 &  2.614 & 92.333 & 43.700 & 77.000 \\
\quad $-$ FreqEmb (using global embedding)
& 10.176 & 9.238 & 1.983 & 0.889 & 2.420& 90.000 & 41.158 & 78.667 \\
\quad $-$ FreqGating (using addition)
& 10.153 & 9.122 & 1.975 & 0.888 & 2.452 & 89.333&  45.316 & 75.000 \\
\bottomrule
\end{tabular}
\end{table*}

\subsubsection{Target-Present Extraction}

% \subsection{Performance on Simulated Test Sets}

Table \ref{tab:sim_enroll_tse_results} reports the performance of V$1$ variants on simulated test sets when target speaker is present.
We observe that MC-TSE-SSE-V$1$ consistently outperforms LookOnceToHear-V$1$ on all target-present test sets (EE$_0$-EE$_4$ and TSE$_0$-TSE$_4$). 
Across all EE test sets, the average SDR improvement is $\sim$$1.0$ dB, while the average SI-SDR improvement is $\sim$$0.5$ dB.
For EE$_0$ and EE$_1$, which contain one interference speaker, our method achieves consistent SDR improvements of $0.8$ and $1.0$ dB, respectively.
The largest SDR improvement occurs on EE$2$ (from $9.2$ to $11.3$ dB), which only contains noise but no interference speakers, and its SI-SDR also improves from $7.4$ to $8.2$ dB. 
The target-only EE$3$ shows the smallest SDR improvement (from $10.9$ to $11.3$ dB).
The more challenging EE$_4$ condition with two interferencespeakers and noise, it maintains improvements of $1.0$ dB in SDR and $0.5$ dB in SI-SDR.
Our method achieves average improvements of $0.04$ in PESQ, $0.02$ in STOI, and $0.15$ in DNSMOS (OVRL).
In the TSE stage, SI-SDR improves by more than $3.0$ dB on all test sets, with the largest improvement on TSE$_0$ (from $5.2$ to $9.5$ dB), which contains one interferer and noise.
For TSE$_1$ and TSE$_2$, which contain one interference speaker or noise, SI-SDR improves from $6.6$ to $10.4$ dB and from $7.6$ to $10.7$ dB, respectively.
On the target-only TSE$_3$, SI-SDR increases from $10.2$ to $13.5$ dB, indicating improved target speech enhancement (i.e., dereverberation) even without interference speakers or background noise.
Under the more challenging TSE$_4$ condition with two interference speakers and noise, our method maintains a $3.2$ dB SI-SDR improvement, demonstrating effectiveness in cases with increased interference complexity.
Similar trends are observed in PESQ and STOI.
These results suggest that the proposed seamless enrollment framework improves extraction performance while maintaining a computational cost of $\sim$$1.0$ GMAC/s.

% (range from $0.36$ to $2.17$ dB)
% For SSE, the lightweight CausalTFGridNet-V$1$ consistently outperforms GTCRN and TFSkiMNet across all simulated conditions. 
% Notably, it requires only $1.05$ GMACs/s, $\sim$$18.8\%$ fewer than TFSkiMNet, while achieving better enhancement performance. 
% Even under the challenging SSE$_4$ subset involving two interference speakers and background noise, it maintains an SI-SDR of $7.8$ dB, outperforming GTCRN and TFSkiMNet respectively by $2.2$ and $0.9$ dB. 
% These results demonstrate the effectiveness of the proposed lightweight causal architecture in recovering frontal target speech in noisy-reverberant conditions.
% For TSE, CausalTFGridNet-V$1$ outperforms GTCRN across all simulated conditions. 
% Although its performance is comparable to to TFSkiMNet, it requires $12.3\%$ fewer GMACs/s.
% These results suggest that the proposed lightweight architecture is particularly effective for frontal target speech enhancement while maintaining competitive performance for speaker-conditioned extraction.

Table \ref{tab:real_enroll_tse_results} presents the results of the V$1$ variants on real-recorded test sets when target speaker is present. 
Our method consistently outperforms LookOnceToHear-V$1$ in SDR and SI-SDR across all test sets, achieving average SI-SDR improvements of $1.8$ dB for EE and $2.4$ dB for TSE.
For EE, the largest SI-SDR improvement occurs on EE$_2$ (from $5.7$ to $8.4$ dB), while the improvement is relatively limited on EE$_4$ ($0.8$ dB), suggesting that multiple interference speakers remain challenging for seamless enrollment.
For TSE, the largest SI-SDR improvement occurs on TSE$_1$ (from $6.1$ to $9.9$ dB), which contains one interference speaker without noise.
Even under the more challenging TSE$_4$ condition with two interference speakers and noise, SI-SDR improves from $7.7$ to $10.3$ dB.
In contrast, the target-only TSE$_3$ shows a smaller improvement of $0.7$ dB, suggesting that the proposed speaker conditioning is particularly beneficial for discriminating target speech from interference speakers.
These improvements are accompanied by consistent gains in PESQ and STOI across all test sets, demonstrating the effectiveness of the proposed method on real-recorded mixtures.

% For SSE, CausalTFGridNet-V$1$ consistently outperforms GTCRN and achieves competitive performance with TFSkiMNet. 
% On the challenging SSE$_4$, it achieves an SI-SDR of $7.3$ dB, outperforming TFSkiMNet by $1.0$ dB. For subsequent TSE, CausalTFGridNet-V$1$ outperforms GTCRN across all recorded conditions, with particularly notable improvements over TFSkiMNet on TSE$_2$ and TSE$_4$, achieving SI-SDR gains of $2.3$ and $0.7$ dB, respectively. 
% These results suggest that the proposed lightweight architecture maintains its effectiveness under real-world acoustic conditions.

\subsubsection{Target-Absent Suppression}

Table \ref{tab:absent_results} compares target-absent suppression during enrollment (EE$_5$) and extraction (TSE$_5$) on simulated and real-recorded test sets.
MC-TSE-SSE-V$1$ achieves the highest ESR among the lightweight baselines on both simulated and real-recorded test sets. 
For EE$_5$, ESR improves by $4.9$ and $3.8$ dB on simulated and recorded test sets, respectively, indicating more effective suppression of non-target speech during enrollment.
In particular, it achieves $42.2$ dB ESR on recorded TSE$_5$, compared with $33.3$ dB for LookOnceToHear-V$1$. 
This suggests that the proposed speaker conditioning (FreqEmb + FreqGating) and pVAD branch is effective at suppressing non-target speech during speaker-conditioned extraction.

\subsection{Ablation Study}

To examine the contribution of each component under limited computational costs, we conduct all ablation studies of TSE based on the V$1$ variant.
As shown in Table \ref{tab:ablation}, for target-present condition, we report the results on the most challenging TSE$_4$, which contains two interference speakers and one noise source.
For target-absent condition, we report the results on TSE$_5$.
In addition to average performance, we further report the percentages of samples achieving SI-SDR $>6$ dB and ESR $>15$ dB to assess extraction and suppression reliability, respectively.

We observe that pVAD and HNS are particularly important for target-absent robustness.
Removing pVAD drastically reduces ESR from $51.3$ to $13.6$ dB and the percentage of samples achieving ESR $>15$ dB from $87.3\%$ to $32.3\%$.
Removing HNS decreases these values to $32.0$ dB and $62.0\%$, respectively, despite relatively small changes in target-present performance.
These results highlight their complementary roles in suppressing non-target speech and improving speaker discrimination, respectively.
Spatial features and training objectives also contribute to reliable extraction.
Removing IPD and ILD reduces TSE$_4$ SI-SDR from $9.8$ to $8.8$ dB, demonstrating the benefit of spatial information beyond speaker-identity conditioning.
Among loss-related ablations, removing SI-SNR scaling causes the largest SI-SDR degradation, to $8.1$ dB, and reduces the percentage of samples achieving SI-SDR $>6$ dB to $87.0\%$.
Removing the spectral $L_1$ loss also reduces extraction quality.
Interestingly, removing spectral compression slightly improves SDR and PESQ but degrades SI-SDR and target-absent suppression, indicating that conventional speech-quality metrics alone do not fully reflect extraction reliability.
These results demonstrate that the proposed components serve complementary purposes: pVAD and HNS primarily improve target rejection, while spatial features and the training objectives contribute to accurate target extraction.
Their combination provides a favorable balance between extraction quality and suppression robustness, both of which are essential for practical hearable applications.

Removing either FreqEmb or FreqGating consistently degrades both extraction and suppression performance.
For ``$-$ FreqEmb'', 
% we replace the frequency-aware speaker embedding with a a frequency-independent global embedding.
we obtain a global speaker embedding by pooling the enrollment features across time and frequency, and broadcast it along the frequency dimension for conditioning through FreqGating.
For ``$-$ FreqGating'', we retain FreqEmb but remove the FreqGating module and directly add FreqEmb to the intermediate T-F representations produced by TSE network blocks.
Removing FreqEmb reduces SI-SDR on TSE$_4$ from $9.8$ to $9.2$ dB and ESR on TSE$_5$ from $51.3$ to $41.2$ dB, whereas removing FreqGating lowers SI-SDR on TSE$_4$ to $9.1$ dB and the proportion of TSE$_5$ samples with ESR $>15$ dB to $75.0\%$.
Both FreqEmb and FreqGating are necessary modules, removing either one consistently degrades both speech extraction and interference suppression.

\begin{figure*}
    \centering
    \includegraphics[width=1.0\linewidth]{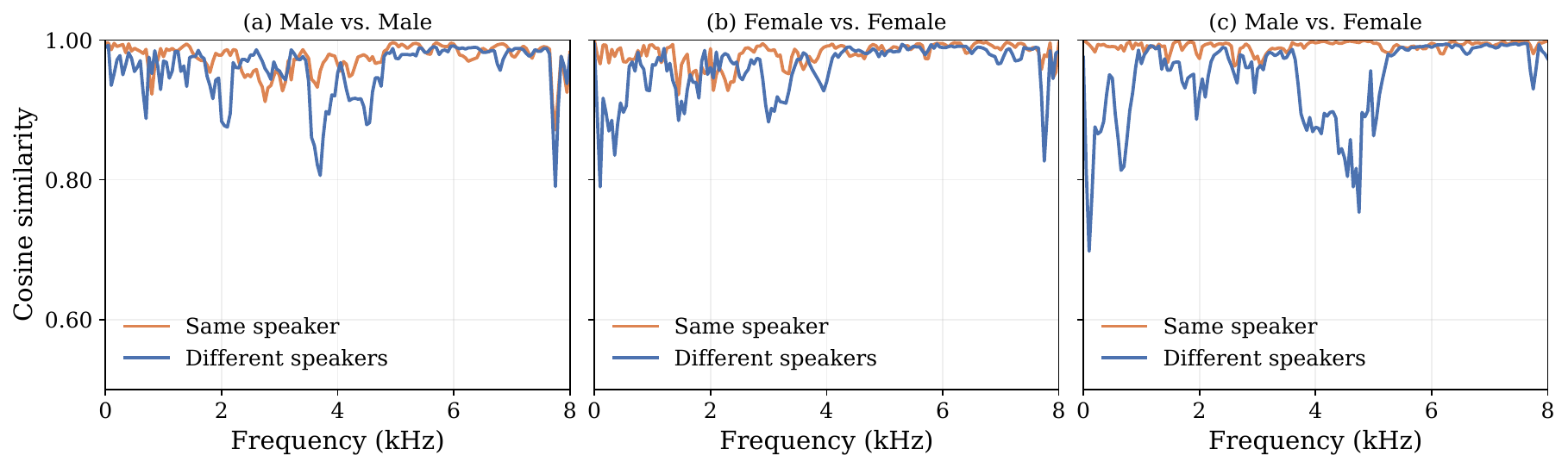}
    \caption
    {
    Frequency-wise cosine similarity of FreqEmb extracted from different noisy-reverberant enrollment utterances.
    Three speaker-pair configurations are considered: (a) male--male, (b) female--female, and
    (c) male--female.
    For each configuration, the same-speaker similarity is computed between two utterances from the same speaker, while the different-speaker similarity is computed between utterances from two distinct speakers at corresponding frequency bins.
    }
    \label{fig:freqemb_discriminability}
\end{figure*}

\subsection{Speaker Discriminability across Frequency Bands}

To investigate the speaker-discriminative ability of the proposed FreqEmb in MC-TSE-SSE-V$1$, we compute the frequency-wise cosine similarity between embeddings extracted from different noisy-reverberant enrollment utterances.
We consider three speaker-pair configurations: male \textit{vs.} male, female \textit{vs.} female, and male \textit{vs.} female.
As shown in Fig. \ref{fig:freqemb_discriminability}, across all three speaker-pair configurations, same-speaker embeddings generally exhibit higher cosine similarity than different-speaker embeddings, with the differences being more pronounced at lower frequencies.
Interestingly, these discriminative frequency regions vary across speaker pairs, suggesting that speaker-discriminative information is frequency-dependent rather than uniformly distributed.
In contrast, both similarities approach unity at higher frequencies, indicating limited speaker discriminability in these regions. 
These observations suggest that (a) FreqEmb captures frequency-dependent speaker characteristics, with discriminative information concentrated primarily in low- and mid-frequency bands, and (b) FreqEmb can retain frequency-dependent variations, which can likely be useful for distinguishing target and interference speakers.

\begin{figure}
    \centering
    \includegraphics[width=1.0\linewidth]{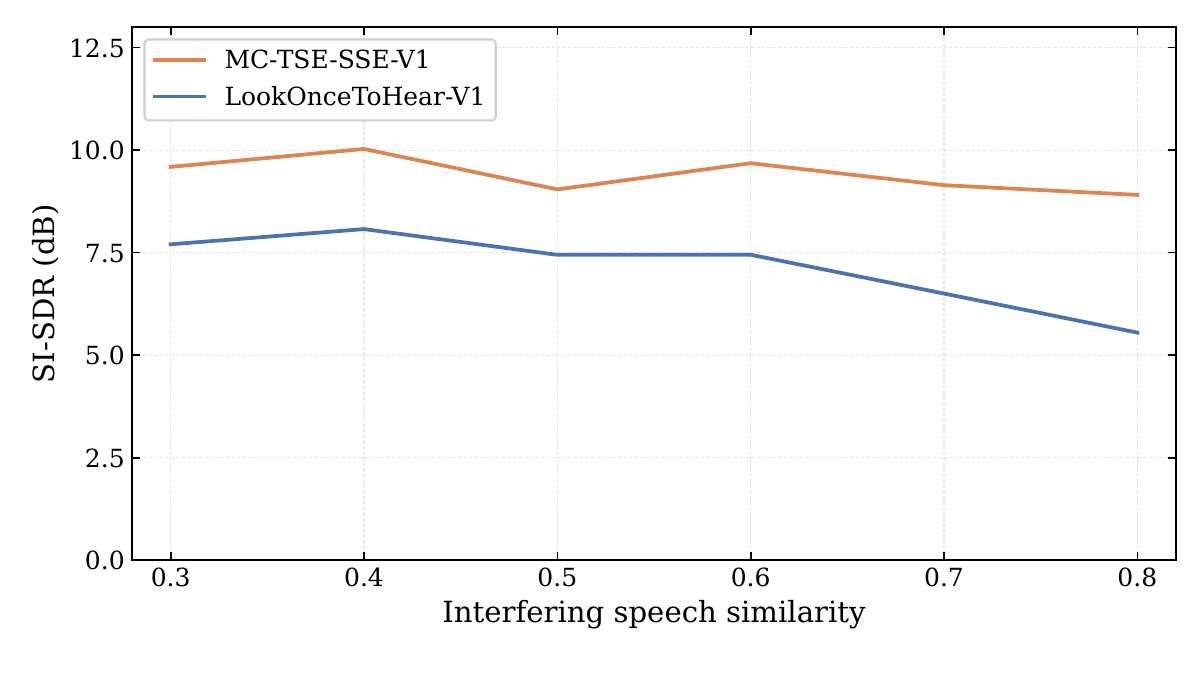}
    \caption
    {
    Effects of similarity between target and interfering speakers on simulated TSE$_4$.
    }
    \label{fig:sisdr_vs_similarity}
\end{figure}

\subsection{Effects of Target and Interferer Similarity}

In Fig. \ref{fig:sisdr_vs_similarity}, we select the simulated TSE$_4$, which contains two interfering speakers and one noise, to evaluate TSE performance under challenging interference conditions at different levels of interfering speech similarities.
Similarity is measured as the average cosine distance between speaker embeddings extracted from the target and two interfering speech.
As speaker similarity increases, MC-TSE-SSE-V$1$ maintains relatively stable SI-SDR, whereas LookOnceToHear-V$1$ degrades markedly at high similarity. 
This indicates our method better distinguishes the target speaker from similar interferers.

\begin{figure}
    \centering
    \includegraphics[width=1.0\linewidth]{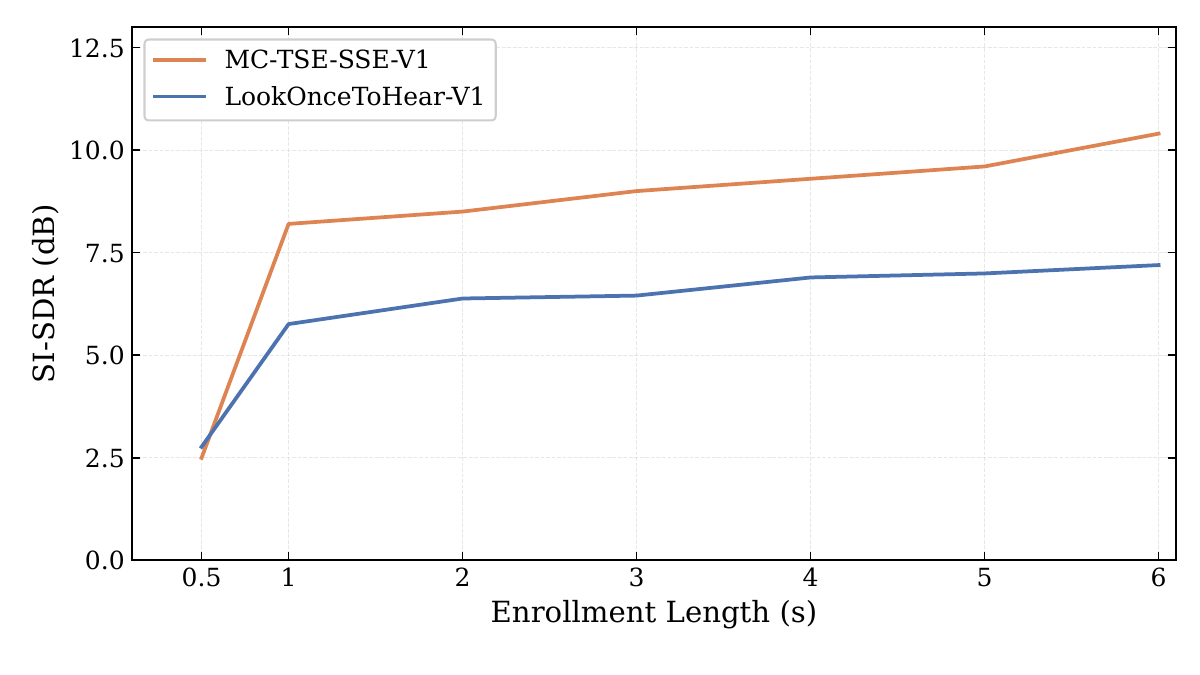}
    \caption{
    Effects of MC-TSE-SSE-V$1$ vs. LookOnceToHear-V$1$ for various enrollment length on simulated TSE$_4$.
    }
    \label{fig:enrollment_convergence}
\end{figure}

\subsection{Effects of Enrollment Length}

Fig. \ref{fig:enrollment_convergence} evaluates the effectiveness of the proposed causally computed frequency-aware speaker embedding (FreqEmb) against the non-causally computed global speaker embedding (GlobalEmb) used in \textit{Look Once to Hear}.
This comparison can examine the impact of retaining frequency-specific speaker information on TSE performance across different enrollment lengths.
Both systems improve most sharply when enrollment increases from $0.5$ to $1$ s, which indicates that very short enrollment provides insufficient speaker information.
Beyond $1$ s, MC-TSE-SSE-V1 continues to benefit from additional enrollment speech, whereas LookOnceToHear-V$1$ improves more modestly.
Notably, under similarly low computational budgets of approximately $1$ GMACs/s, our method with only $1$ s of enrollment outperforms LookOnceToHear-V$1$ with $6$ s, demonstrating the effectiveness of FreqEmb in providing more informative speaker conditioning with limited enrollment speech.

% As enrollment length increases, all methods generally achieve higher SI-SDRi, with the largest gains occurring between $0.5$ and $1$ s.
% Beyond $2$ s, both FreqEmb and GlobalEmb yield only modest further improvements.
% For the V$1$ variants, CausalTFGridNet with FreqEmb outperforms LookOnceToHear with GlobalEmb for enrollment lengths of $1$ s or longer, and the gap reaches approximately $1.8$ dB at $6$ s.
% For the V$2$ variants, LookOnceToHear consistently achieves higher SI-SDRi, while CausalTFGridNet remains within approximately $1$ dB across all enrollment lengths.
% These results demonstrate that the proposed system achieves competitive extraction performance at a substantially lower computational cost while enabling seamless, streaming speaker enrollment.

% As the length of enrollment increases, all methods achieve higher SI-SDRi, with particularly pronounced improvements in the first second.
% FreqEmb consistently outperforms GlobalEmb across all enrollment lengths, suggesting that preserving frequency-dependent speaker information provides more effective conditioning than collapsing it into a single global representation.
% Although \textit{Look Once to Hear} achieves higher SI-SDRi, it relies on a computationally expensive non-causal enrollment network.
% In contrast, the proposed FreqEmb supports causal, streaming enrollment while maintaining competitive extraction performance.

\begin{table*}[t]
    \centering
    \sisetup{table-format=2.1,round-mode=places,round-precision=2,table-number-alignment=center,detect-weight=true,detect-inline-weight=math}
    \fontsize{7}{8}\selectfont
    \caption{
    Performance comparison of V2 variants on simulated and real-recorded test sets.
    }
    \label{tab:v2_results}
    \setlength{\tabcolsep}{5pt}
    \begin{tabular}{
    l
    S[table-format=2.1,round-precision=1] 
    S[table-format=2.1,round-precision=1] 
    S[table-format=2.1,round-precision=1] 
    S[table-format=2.1,round-precision=1] 
    S[table-format=2.1,round-precision=1] 
    S[table-format=2.1,round-precision=1] 
    S[table-format=2.1,round-precision=1] 
    S[table-format=2.1,round-precision=1] 
    }
    \toprule
     & \multicolumn{2}{c}{SI-SDR (dB) on EE$_4$} & \multicolumn{2}{c}{SI-SDR (dB) on TSE$_4$} & \multicolumn{2}{c}{ESR (dB) on EE$_5$} & \multicolumn{2}{c}{ESR (dB) on TSE$_5$} \\
     \cmidrule(lr){2-3}\cmidrule(lr){4-5} \cmidrule(lr){6-7}\cmidrule(lr){8-9}
    System & {Simulated} & {Recorded} & {Simulated} & {Recorded} & {Simulated} & {Recorded} & {Simulated} & {Recorded} \\
    \midrule
    {LookOnceToHear-V$2$}  & 11.0 & 9.6 & 11.7 & 11.9 & 52.3 & 46.9 & 55.6 & 70.8 \\
    % B=4, D=H=64, freq_emb_dim=128
    {MC-TSE-SSE-V$2$} & 10.3 & 9.5 & 12.1 & 12.5 & 47.2 & 53.5 & 65.5 & 68.3   \\
    \bottomrule
    \end{tabular}
\end{table*}

\subsection{Comparison with Original Look Once to Hear under Same Configuration}

As shown in Table \ref{tab:model_params}, the LookOnceToHear-V$2$ variant matches the original system configuration of \textit{Look Once to Hear} \cite{veluri2024look}, while the TSE network of our MC-TSE-SSE-V$2$ is designed to have approximately the same % embedding dimension of T-F unit and hidden size of RNN 
computational cost as the TSE network of the original implementation ($6.68$ vs. $6.31$ GMACs/s) for a fair comparison.
Despite this matched network configuration, our enrollment network of MC-TSE-SSE-V$2$ is substantially lighter, requiring only $6.48$ GMACs/s and $0.52$ M parameters versus $21.79$ GMACs/s and $4.02$ M parameters for LookOnceToHear-V$2$.
Although both are built upon the TFGridNet architecture, the reduced cost stems from the fact that LookOnceToHear-V$2$ directly estimates a global speaker embedding with a non-causal, self-attention-based network, whereas our enrollment network is causal and attention-free, performing enrollment speech enhancement and updating a frequency-aware speaker embedding in an online, streaming manner.

Table \ref{tab:v2_results} compares the performance of the V$2$ variants on simulated and real-recorded test sets.
For target-present scenarios, MC-TSE-SSE-V$2$ outperforms LookOnceToHear-V$2$ on TSE$_4$ by $0.4$ dB ($12.1$ vs. $11.7$ dB) and $0.6$ dB ($12.5$ vs. $11.9$ dB) on simulated and real-recorded test sets, respectively.
However, MC-TSE-SSE-V$2$ achieves lower SI-SDR on EE$_4$ for both simulated and real-recorded test sets.
The slightly lower SI-SDR on EE$_4$ may be attributed to its causal enrollment network, which lacks access to global context compared with the non-causal network in LookOnceToHear-V$2$.
Nevertheless, the causal enrollment network of MC-TSE-SSE-V$2$ achieves comparable enhancement performance with a much lower computational cost ($6.48$ vs. $21.79$ GMACs/s), with gaps of only $0.1$ dB ($9.5$ vs. $9.6$ dB) on real-recorded EE$_4$. 
On the target-absent sets (EE$_5$ and TSE$_5$), MC-TSE-SSE-V$2$ also achieves ESR comparable to LookOnceToHear-V$2$. 
MC-TSE-SSE-V$2$ achieves higher ESR on simulated TSE$_5$ ($65.5$ vs. $55.6$ dB) and real-recorded EE$_5$ ($53.5$ v.s $46.9$ dB) test sets, but lower ESR on simulated EE$_5$ ($47.2$ vs. $52.3$ dB) and real-recorded TSE$_5$ ($68.3$ vs. $70.8$ dB) test sets.
Overall, these results show competitive performance of the proposed MC-TSE-SSE-V$2$, particularly in target-present extraction, while revealing a minor difference in target-absent suppression.

\section{Conclusion}\label{sec:con}

We have proposed a low-complexity causal MC-TSE system with SSE for hearable devices. 
Different from TSE systems relying on a pre-recorded enrollment utterance, it performs frontal speech enhancement and frequency-aware speaker embedding extraction jointly in a causal, streaming manner. 
The enrolled speaker embedding is then used to condition a lightweight CausalTFGridNet for continuous TSE, without requiring the target speaker to remain within the frontal region after enrollment.
Extensive experiments on both simulated and real-recorded data demonstrate that the proposed system achieves strong TSE performance under a variety of interference and noise conditions, while also providing effective suppression when the enrolled speaker is absent. 
The ablation studies verify the importance of pVAD, HNS, spatial cues, and training objectives. 
Compared with computationally-intensive implicit-enrollment approaches (i.e., Look Once to Hear), the proposed system dramatically reduces the model size, computational cost, and run-time memory, providing a more favorable trade-off for resource-constrained deployment.
We have successfully deployed the complete system on a hearable prototype with a web-based control interface.
This success demonstrates the feasibility of integrating SSE and continuous TSE into practical hearables.

\printcredits

\section*{Declaration of competing interest}

The authors declare that they have no known competing financial interests or personal relationships that could have appeared to influence the work reported in this paper.

% \section*{Data availability}

% Data will be made available on request.
% The data that has been used is confidential.
%\section*{Acknowledgment}

%\bibliographystyle{cas-model2-names}
\bibliographystyle{unsrt}
\bibliography{cas-refs}

@string{icassp = "Proc. ICASSP"}

@string{interspeech = "Proc. Interspeech"}

@string{dcase = "Proc. DCASE"}

@string{ieee-taslp = "IEEE Trans. Audio, Speech, Lang. Process."}

@string{ieee-acm-taslp = "IEEE/ACM Trans. Audio, Speech, Lang. Process."}

@string{ieee-spl = "IEEE Signal Process. Lett."}

@string{iclr = "Proc. ICLR"}

@string{neurips = "Proc. NeurIPS"}

@string{chi = "Proc. ACM CHI"}

@string{apsipa = "Proc. APSIPA"}

@inproceedings{cho2014learning,
  title={{Learning Phrase Representations using RNN Encoder–Decoder for Statistical Machine Translation}},
  author={Cho, Kyunghyun and Van Merri{\"e}nboer, Bart and others},
  booktitle={Proc. EMNLP},
  pages={1724--1734},
  year={2014}
}

@inproceedings{robinson2020contrastive,
  title={{Contrastive Learning with Hard Negative Samples}},
  author={Robinson, Joshua and Chuang, Ching-Yao and others},
  booktitle={Proc. ICLR},
  year={2021},
}

@inproceedings{okabe18_interspeech,
  title     = {{Attentive Statistics Pooling for Deep Speaker Embedding}},
  author    = {Koji Okabe and Takafumi Koshinaka and Koichi Shinoda},
  year      = {2018},
  booktitle = interspeech,
  pages     = {2252--2256},
}

@article{zhu2025ssdq,
  title={{SSDQ: Target Speaker Extraction via Semantic and Spatial Dual Querying}},
  author={Zhu, Xinjia and Qian, Xinyuan and Liang, Dong},
  journal=ieee-spl,
  volume={32},
  pages={3167--3171},
  year={2025},
}

@inproceedings{choi2025multichannel,
  title={{Multichannel-to-Multichannel Target Sound Extraction using Direction and Timestamp Clues}},
  author={Choi, Dayun and Choi, Jung-Woo},
  booktitle= icassp,
  pages={1--5},
  year={2025},
}

@inproceedings{alcala2025location,
  title={{Location-Aware Target Speaker Extraction for Hearing Aids}},
  author={Alcala Padilla, Daniel-Jos{\'e} and Westhausen, Nils L and Vivekananthan, Swati and Meyer, Bernd T},
  booktitle=interspeech,
  pages={2975--2979},
  year={2025}
}

@inproceedings{chi2025end,
  title={{End-to-End Multi-Channel Speaker Extraction and Binaural Speech Synthesis}},
  author={Chi, Cheng and Li, Xiaoyu and Ke, Yuxuan and Ni, Qunping and others},
  booktitle={Proc. APSIPA ASC},
  pages={950--955},
  year={2025},
}

@article{Chen2024SoundBubble,
author = {Chen, Tuochao and Itani, Malek and Eskimez, Sefik Emre and Yoshioka, Takuya and Gollakota, Shyamnath},
issn = {25201131},
journal = {Nature Electronics},
title = {{Hearable Devices with Sound Bubbles}},
volume={7},
number={11},
pages={1047--1058},
year={2024},
}

@inproceedings{veluri2024look,
  title={{Look Once to Hear: Target Speech Hearing with Noisy Examples}},
  author={Veluri, Bandhav and Itani, Malek and Chen, Tuochao and Yoshioka, Takuya and Gollakota, Shyamnath},
  booktitle={Proc. CHI},
  pages={1--16},
  year={2024}
}

@inproceedings{lin2021sparsely,
  title={{Sparsely Overlapped Speech Training in the Time Domain: Joint Learning of Target Speech Separation and Personal Vad Benefits}},
  author={Lin, Qingjian and Yang, Lin and Wang, Xuyang and Xie, Luyuan and Jia, Chen and Wang, Junjie},
  booktitle={Proc. APSIPA ASC},
  pages={689--693},
  year={2021},
}

@article{zhang2025doa,
  title={{DOA or Speaker Embedding: Which is Better for Multi-Microphone Target Speaker Extraction}},
  author={Zhang, Shuang and Zhang, Jie and Wang, Yichi and Yan, Haoyin},
  journal= ieee-spl,
  year={2025},
}

@inproceedings{ling2026mc,
  title={{MC-LExt: Multi-Channel Target Speaker Extraction with Onset-Prompted Speaker Conditioning Mechanism}},
  author={Ling, Tongtao and He, Shulin and Shen, Pengjie and Wang, Zhong-Qiu},
  booktitle= icassp,
  pages={18967--18971},
  year={2026},
}

@inproceedings{zhang22da_interspeech,
  title     = {{Streaming End-to-End Multilingual Speech Recognition with Joint Language Identification}},
  author    = {Chao Zhang and Bo Li and Tara Sainath and Trevor Strohman and Sepand Mavandadi and Shuo-Yiin Chang and Parisa Haghani},
  year      = {2022},
  booktitle = interspeech,
  pages     = {3223--3227},
}

@article{hinton2015distilling,
  title={{Distilling the Knowledge in a Neural Network}},
  author={Hinton, Geoffrey and Vinyals, Oriol and Dean, Jeff},
  journal={arXiv:1503.02531},
  year={2015}
}

@inproceedings{Snyder2018xvector,
author = {Snyder, David and Garcia-Romero, Daniel and Sell, Gregory and Povey, Daniel and Khudanpur, Sanjeev},
booktitle = icassp,
pages = {5329--5333},
title = {{X-Vectors: Robust DNN Embeddings for Speaker Recognition}},
year = {2018}
}

@inproceedings{zhang2025multi,
  title={{Multi-Level Speaker Representation for Target Speaker Extraction}},
  author={Zhang, Ke and Li, Junjie and Wang, Shuai and Wei, Yangjie and Wang, Yi and Wang, Yannan and Li, Haizhou},
  booktitle= icassp,
  pages={1--5},
  year={2025},
}

@inproceedings{chen23k_interspeech,
  title     = {{MC-SpEx: Towards Effective Speaker Extraction with Multi-Scale Interfusion and Conditional Speaker Modulation}},
  author    = {Jun Chen and Wei Rao and Zilin Wang and Jiuxin Lin and Yukai Ju and Shulin He and Yannan Wang and Zhiyong Wu},
  year      = {2023},
  booktitle = interspeech,
  pages     = {4034--4038},

}

@inproceedings{le2019sdr,
  title={{SDR--Half-Baked or Well Done?}},
  author={Le Roux, Jonathan and Wisdom, Scott and Erdogan, Hakan and Hershey, John R},
  booktitle={Proc. ICASSP},
  pages={626--630},
  year={2019},
}

@inproceedings{rix2001perceptual,
  title={{Perceptual Evaluation of Speech Quality (PESQ)-A New Method for Speech Quality Assessment of Telephone Networks and Codecs}},
  author={Rix, Antony W and Beerends, John G and Hollier, Michael P and Hekstra, Andries P},
  booktitle={Proc. ICASSP},
  volume={2},
  pages={749--752},
  year={2001},
}

@inproceedings{taal2010short,
  title={{A Short-Time Objective Intelligibility Measure for Time-Frequency Weighted Noisy Speech}},
  author={Taal, Cees H and Hendriks, Richard C and others},
  booktitle={Proc. ICASSP},
  pages={4214--4217},
  year={2010},
}

@article{Zmolikova2023SPM,
author = {Zmolikova, Katerina and Delcroix, Marc and Ochiai, Tsubasa and Kinoshita, Keisuke and others},
eprint = {2301.13341},
issn = {15580792},
journal = {IEEE Signal Processing Magazine},
number = {3},
pages = {8--29},
title = {{Neural Target Speech Extraction: An Overview}},
volume = {40},
year = {2023}
}

@inproceedings{xu2026target,
  title={{Target Speaker Extraction through Comparing Noisy Positive and Negative Audio Enrollments}},
  author={Xu, Shitong and Yang, Yiyuan and Trigoni, Niki and Markham, Andrew},
  booktitle=neurips,
  volume={38},
  pages={71624--71654},
  year={2026},
}

@article{Williamson2016,
author = {Williamson, Donald S. and Wang, Yuxuan and Wang, D.L.},
journal = ieee-acm-taslp,
pages = {483--492},
volume={24},
number={3},
title = {{Complex Ratio Masking for Monaural Speech Separation}},
year = {2016}
}

@inproceedings{variani2014deep,
  title={{Deep Neural Networks for Small Footprint Text-Dependent Speaker Verification}},
  author={Variani, Ehsan and Lei, Xin and McDermott, Erik and Moreno, Ignacio Lopez and Gonzalez-Dominguez, Javier},
  booktitle=icassp,
  pages={4052--4056},
  year={2014},
}

@inproceedings{fedorov20_interspeech,
  title     = {{TinyLSTMs: Efficient Neural Speech Enhancement for Hearing Aids}},
  author    = {Igor Fedorov and Marko Stamenovic and Carl Jensen and Li-Chia Yang and others},
  year      = {2020},
  booktitle = interspeech,
  pages     = {4054--4058},
}

@misc{SileroVAD,
  author = {Silero Team},
  title = {{Silero VAD: Pre-Rrained Enterprise-Grade Voice Activity Detector (VAD), Number Detector and Language Classifier}},
  year = {2024},
}

@inproceedings{reddy2021dnsmos,
  title={{DNSMOS: A Non-Intrusive Perceptual Objective Speech Quality Metric to Evaluate Noise Suppressors}},
  author={Reddy, Chandan KA and Gopal, Vishak and Cutler, Ross},
  booktitle = icassp,
  pages={6493--6497},
  year={2021},
}

@inproceedings{elminshawi2023beamformer,
  title={{Beamformer-Guided Target Speaker Extraction}},
  author={Elminshawi, Mohamed and Chetupalli, Srikanth Raj and Habets, Emanu{\"e}l AP},
  booktitle= icassp,
  pages={1--5},
  year={2023},
}

@inproceedings{ge2022spex,
  title={{L-SpEx: Localized Target Speaker Extraction}},
  author={Ge, Meng and Xu, Chenglin and Wang, Longbiao and Chng, Eng Siong and Dang, Jianwu and Li, Haizhou},
  booktitle=icassp,
  pages={7287--7291},
  year={2022},
}

@article{wang2025superm2m,
  title={{SuperM2M: Supervised and Mixture-to-Mixture Co-Learning for Speech Enhancement
and Noise-Robust ASR}},
  author={Wang, Zhong-Qiu},
  journal={Neural Networks},
  volume={188},
  pages={107408},
  year={2025},
}

@article{Tan2022NSF,
author = {Tan, Ke and Wang, Zhong-Qiu and others},
journal = ieee-acm-taslp,
pages = {605--621},
title = {{Neural Spectrospatial Filtering}},
volume = {30},
year = {2022}
}

@inproceedings{Wichern2019,
author = {Wichern, Gordon and Antognini, Joe and Flynn, Michael and Zhu, Licheng Richard and McQuinn, Emmett and Crow, Dwight and Manilow, Ethan and {Le Roux}, Jonathan},
booktitle = interspeech,
pages = {1368--1372},
title = {{WHAM!: Extending Speech Separation to Noisy Environments}},
year = {2019}
}

@inproceedings{panayotov2015librispeech,
  title={{LibriSpeech: An ASR Corpus Based on Public Domain Audio Books}},
  author={Panayotov, Vassil and Chen, Guoguo and Povey, Daniel and Khudanpur, Sanjeev},
  booktitle = {Proc. ICASSP},
  pages={5206--5210},
  year={2015},
}

@article{Vincent2006a,
author = {Vincent, Emmanuel and Gribonval, R{\'{e}}mi and F{\'{e}}votte, C{\'{e}}dric},
doi = {10.1109/TSA.2005.858005},
isbn = {1558-7916},
issn = {15587916},
journal = ieee-taslp,
number = {4},
pages = {1462--1469},
title = {{Performance Measurement in Blind Audio Source Separation}},
volume = {14},
year = {2006}
}

@article{Wang2018combiningspectralspatial,
author = {Wang, Zhong-Qiu and others},
journal = ieee-acm-taslp,
number = {2},
pages = {457--468},
title = {{Combining Spectral and Spatial Features for Deep Learning Based Blind Speaker Separation}},
volume = {27},
year = {2019}
}

@article{Wang2023TFGridNet,
author = {Wang, Zhong-Qiu and Cornell, Samuele and Choi, Shukjae and Lee, Younglo and Kim, Byeong-Yeol and Watanabe, Shinji},
journal = ieee-acm-taslp,
pages = {3221--3236},
title = {{TF-GridNet: Integrating Full- and Sub-Band Modeling for Speech Separation}},
volume = {31},
year = {2023}
}

@article{zmolikova2023neural,
  title={{Neural Target Speech Extraction: An Overview}},
  author={Zmolikova, Katerina and Delcroix, Marc and Ochiai, Tsubasa and Kinoshita, Keisuke and others},
  journal={IEEE Signal Processing Magazine},
  volume={40},
  number={3},
  pages={8--29},
  year={2023},
}

@inproceedings{desplanques2020ecapa,
  title={{ECAPA-TDNN: Emphasized Channel Attention, Propagation and Aggregation in TDNN Based Speaker Verification}},
  author={Desplanques, Brecht and Thienpondt, Jenthe and Demuynck, Kris},
  booktitle={Proc. Interspeech},
  pages={3830--3834},
  year={2020},
}

@inproceedings{wu2025ts,
  title={{TS-TFGridNet: Extending TFGridNet for Label-Queried Target Sound Extraction via Embedding Concatentaiton}},
  author={Wu, Fulin and Wang, Zhong-Qiu},
  booktitle=dcase,
  year={2025},
}

@misc{COMSOLMultiphysics,
  author = {{COMSOL AB}},
  title = {{COMSOL Multiphysics}},
  url = {https://www.comsol.com/comsol-multiphysics},
  note = {Accessed: Sep. 21, 2026}
}

@article{lee2017multi,
  title={{Multi-Level and Multi-Scale Feature Aggregation Using Sample-level Deep Convolutional Neural Networks for Music Classification}},
  author={Lee, Jongpil and Nam, Juhan},
  journal={arXiv preprint arXiv:1706.06810},
  year={2017}
}

@inproceedings{gao2019improving,
  title={{Improving Aggregation and Loss Function for Better Embedding Learning in End-to-End Speaker Verification System}},
  author={Gao, Zhifu and Song, Yan and McLoughlin, Ian and Li, Pengcheng and Jiang, Yiheng and Dai, Li-Rong},
  booktitle=interspeech,
  pages={361--365},
  year={2019}
}

@inproceedings{kingma2014adam,
  title={{ADAM: A Method for Stochastic Optimization}},
  author={Kingma, Diederik P and Ba, Jimmy},
  booktitle={Proc. ICLR},
  year={2015},
}

@article{wang2024online,
  title={{Online Neural Speaker Diarization With Target Speaker Tracking}},
  author={Wang, Weiqing and Li, Ming},
  journal=ieee-acm-taslp,
  volume={32},
  pages={5078--5091},
  year={2024},
}

@article{liang2025ls,
  title={{LS-EEND: Long-Form Streaming End-to-End Neural Diarization with Online Attractor Extraction}},
  author={Liang, Di and Li, Xiaofei},
  journal=ieee-taslp,
  year={2025},
  volume={33},
  number={},
  pages={3568-3581},
}

@inproceedings{liang2024frame,
  title={{Frame-wise Streaming End-to-End Speaker Diarization with Non-Autoregressive Self-Attention-Based Attractors}},
  author={Liang, Di and Shao, Nian and Li, Xiaofei},
  booktitle=icassp,
  pages={10521--10525},
  year={2024},
}

@article{cheng2025sequence,
    author = {Cheng, Ming and Lin, Yuke and Li, Ming},
    title = {{Sequence-to-Sequence Neural Diarization With Automatic Speaker Detection and Representation}},
    journal = ieee-taslp,
    year = {2025},
    volume = {33},
    number = {},
    pages = {2719-2734},
}


% Author biography without author photo.
% Author biography. Author biography. Author biography.
% Author biography. Author biography. Author biography.
% Author biography. Author biography. Author biography.
% Author biography. Author biography. Author biography.
% Author biography. Author biography. Author biography.
% Author biography. Author biography. Author biography.
% Author biography. Author biography. Author biography.
% Author biography. Author biography. Author biography.
% Author biography. Author biography. Author biography.

% \bio{figs/cas-pic1}
% Author biography with author photo.
% Author biography. Author biography. Author biography.
% Author biography. Author biography. Author biography.
% Author biography. Author biography. Author biography.
% Author biography. Author biography. Author biography.
% Author biography. Author biography. Author biography.
% Author biography. Author biography. Author biography.
% Author biography. Author biography. Author biography.
% Author biography. Author biography. Author biography.
% Author biography. Author biography. Author biography.

% \bio{figs/cas-pic1}
% Author biography with author photo.
% Author biography. Author biography. Author biography.
% Author biography. Author biography. Author biography.
% Author biography. Author biography. Author biography.
% Author biography. Author biography. Author biography.

\end{document}